\documentclass[11pt]{article}
\usepackage[utf8]{inputenc}
\usepackage[english]{babel}
\usepackage[margin=1in]{geometry}
\usepackage{hyperref}
\hypersetup{colorlinks=true,linkcolor=RoyalBlue,urlcolor=RoyalBlue,citecolor=JungleGreen}
\usepackage[dvipsnames]{xcolor}
\definecolor{Wheat}           {RGB}{96, 87, 70}
\definecolor{Wheat2}          {RGB}{238, 216, 174}
\definecolor{pblue}           {rgb}{0.13, 0.13, 1}
\definecolor{pgreen}          {rgb}{0, 0.5, 0}
\definecolor{pred}            {rgb}{0.9, 0, 0}
\definecolor{pgray}           {RGB}{220,220,220}
\definecolor{IndigoBlue}      {RGB}{9, 131, 146}
\definecolor{RoyalBlueDark}   {RGB}{0, 35, 102}
\definecolor{FullBlue}        {RGB}{0, 0, 255}
\definecolor{NavyBlue}        {RGB}{0, 0, 128}
\definecolor{RoyalBlue}       {RGB}{65, 105, 225}
\definecolor{NavyBlueLight}   {RGB}{25, 116, 210}
\definecolor{AzureBlue}       {RGB}{0, 127, 255}
\definecolor{DodgerBlue}      {RGB}{0, 90, 156}
\definecolor{BlueViolet}      {RGB}{138, 43, 226}
\definecolor{BlueViolet2}     {RGB}{138, 43, 254}
\definecolor{Gold}            {RGB}{255,215,0}
\definecolor{ForestGreen}     {RGB}{34,139,34}        
\definecolor{GrassGreen}      {RGB}{126, 211,	33}     
\definecolor{NeonGreen}       {RGB}{23, 228, 12}       
\definecolor{CadmiumGreen}    {RGB}{0, 107,	60}       
\definecolor{DarkCyanGreen}   {RGB}{0, 120,	60}       
\definecolor{LightCyanGreen}  {RGB}{0, 181,	100}      
\definecolor{SpanishGreen}    {RGB}{0, 145, 80}       
\definecolor{SpringGreen}     {RGB}{0, 178,	88}       
\definecolor{SeaGreen}        {RGB}{46, 139, 87}      
\definecolor{Pink}            {RGB}{255, 81, 199}     
\definecolor{DeepPink}        {RGB}{255, 20, 147}     
\definecolor{BrightPurple}    {RGB}{167, 17, 196}     
\definecolor{BrightViolet}    {RGB}{127, 0, 255}      
\definecolor{FireBrick}       {RGB}{178, 34, 34}      
\definecolor{BrightRed}       {RGB}{255, 32, 50}      
\definecolor{DarkRed}         {RGB}{208, 2, 27}       

\definecolor{DodgerPurple}    {RGB}{144, 19, 254}
\definecolor{DarkYellow}      {RGB}{210, 177, 8}
\definecolor{DarkOrange}      {RGB}{245, 166, 35}
\definecolor{DodgerPurple}    {RGB}{144, 19, 254}
\definecolor{Aqua}            {RGB}{92, 225, 225}
\definecolor{AquaCyan}        {RGB}{33, 211, 195}
\definecolor{Brownish}        {RGB}{115, 65, 55}

\definecolor{PalePink}              {RGB}{255, 207, 220}      
\definecolor{PaleSalmon}            {RGB}{255, 177, 154}      

\definecolor{ChainNavyBlue}         {HTML}{3B3BF4}
\definecolor{ChainBlue}             {HTML}{3399FF}
\definecolor{ChainSkyBlue}          {HTML}{2898D7}
\definecolor{ChainLightBlue}        {HTML}{00B4FF}
\definecolor{ChainCyan}             {HTML}{00F6FF}
\definecolor{ChainTeal}             {HTML}{21d3be}
\definecolor{ChainDarkTeal}         {HTML}{008080}
\definecolor{ChainAqua}             {HTML}{00FFFF}
\definecolor{ChainDarkAqua}         {HTML}{21D3C3}
\definecolor{ChainMint}             {HTML}{0DFFC2}
\definecolor{ChainDarkMint}         {HTML}{07E6A3}
\definecolor{ChainBrown}            {HTML}{A86C5A}
\definecolor{ChainPurple}           {HTML}{C766FF}
\definecolor{ChainRoyalPurple}      {HTML}{B53BF5}
\definecolor{ChainViolet}           {HTML}{783BF5}
\definecolor{ChainLilac}            {HTML}{D199FF}
\definecolor{ChainOrange}           {HTML}{F5AD3B}
\definecolor{ChainFireOrange}       {HTML}{FF6E00}
\definecolor{ChainBrown}            {HTML}{A86C5A}
\definecolor{ChainRed}              {HTML}{F43C73}

\definecolor{Patch}                 {HTML}{FCD9A8}
\definecolor{PatchDarkGreen}        {HTML}{209155}
\definecolor{PatchGreen}            {HTML}{48D97F}
\definecolor{PatchLightGreen}       {HTML}{84E4A7}
\definecolor{PatchRed}              {HTML}{F32A77}
\definecolor{PatchLightRed}         {HTML}{FD9892}
\definecolor{PatchDarkRed}          {HTML}{F32A77}
\definecolor{PatchGold}             {HTML}{FFCC00}
\definecolor{PatchYellow}           {HTML}{FFFE00}

\definecolor{PositiveGreen}         {HTML}{00B258}    
\definecolor{NegativeRed}           {HTML}{F32A77}    
\usepackage{amsthm}

\theoremstyle{plain}
\newtheorem{theorem}{Theorem}[section]
\newtheorem{lemma}[theorem]{Lemma}
\newtheorem{proposition}[theorem]{Proposition}
\newtheorem{corollary}[theorem]{Corollary}

\theoremstyle{definition}

\newtheorem{remark}[theorem]{Remark}
\newtheorem{example}[theorem]{Example}

\usepackage{amsfonts} 
\usepackage{amsmath}
\usepackage{amssymb}
\usepackage{wasysym}
\usepackage{mathtools}
\usepackage{verbatim}
\usepackage{multirow}
\usepackage[single]{accents}
\usepackage{xfrac}
\usepackage{graphicx}
\usepackage{dsfont}
\usepackage{fontawesome5}
\usepackage{scalerel}

\usepackage{bm}

\usepackage{subcaption}
\newcommand*{\abs}[1]               {\left|{#1}\right|}                       

\newcommand*{\norm}[1]              {\left\| {#1} \right\|}                   

\newcommand*{\real}                 {\mathbb{R}}

\newcommand*{\integer}              {\mathbb{Z}}

\usepackage{MnSymbol}

\DeclareFontFamily{U} {MnSymbolC}{}
\DeclareFontShape{U}{MnSymbolC}{m}{n}{
  <-6> MnSymbolC5
  <6-7> MnSymbolC6
  <7-8> MnSymbolC7
  <8-9> MnSymbolC8
  <9-10> MnSymbolC9
  <10-12> MnSymbolC10
  <12-> MnSymbolC12
}{}
\DeclareSymbolFont{MnSyC} {U} {MnSymbolC}{m}{n}

\DeclareMathSymbol{\vdotdot}{\mathbin}{MnSyC}{2}                              

\usepackage{accents}

\newcommand*{\bd}                    {\partial}                  
\newcommand*{\cobd}                  {\delta}                    

\newcommand*{\FN}                    {\mathbb{F}}                

\newcommand*{\cV}                    {\mathcal{V}}                 

\usepackage[normalem]{ulem}

\providecommand*{\ZZ}{\mathbb{Z}}                 
\providecommand*{\hd}{h}                          
\providecommand*{\tl}{t}                          
\providecommand*{\bhd}{\bar h}                    
\providecommand*{\btl}{\bar t}                    
\providecommand*{\TV}{\operatorname{TV}}          
\providecommand*{\cut}{\operatorname{cut}}        

\providecommand*{\onode}{o}                       
\providecommand*{\areaarc}[1]{a_{#1}}             
\providecommand*{\Cells}{\bar K_{d+1}}            
\providecommand*{\bbd}{\bar\partial}              
\providecommand*{\ind}[1]{\mathbf{1}_{#1}}        
\providecommand*{\symdiff}{\mathbin{\triangle}}   
\providecommand*{\vol}{\operatorname{vol}}        
\providecommand*{\Kpunct}{K^{\circ}}              

\graphicspath{{figs}}
\usepackage{enumitem}
\providecommand*{\FNa}{\FN_{\alpha}}
\allowdisplaybreaks

\title{\vspace*{-0.3in} \huge {\bfseries Optimal Homology in Codimension One\\ over the Integers is Network Flow}}
\author{Bala Krishnamoorthy \quad Kostiantyn Lyman \quad Amber Thrall \\
Washington State University}   %
\date{}

\begin{document}
\maketitle
\vspace*{-0.4in}
\begin{abstract}
The optimal homologous cycle problem (OHCP) asks for a minimum-weight $d$-cycle
homologous to a given $d$-cycle $z$ in a simplicial complex $K$; the simplicial flat
norm (SFN) also charges, at a scale $\lambda$, for the volume of the $(d+1)$-chain that
realizes the homology. Over the integers and in codimension one, both problems are
linear programs when $K$ triangulates an orientable manifold or is embedded in
$\mathbb{R}^{d+1}$ (Dey, Hirani and Krishnamoorthy; Ibrahim, Krishnamoorthy and
Vixie), and Sullivan formulated the cycle problem on orientable manifolds as the dual
of a minimum-cost circulation. We make the network-flow structure explicit for both
problems and work out the dictionary between optimal homology and network flow. On
orientable weak $(d+1)$-pseudomanifolds, which include triangulated orientable
manifolds and all complexes embedded in $\mathbb{R}^{d+1}$, and for every integral
$d$-chain $z$, cycle or not, OHCP and SFN are the linear-programming duals of a
minimum-cost circulation on the dual graph plus one node, with one arc per
$(d+1)$-simplex for the volume term, as in the standard reduction of Ahuja, Magnanti
and Orlin; optimal chains are node potentials and reduced costs, and almost-linear-time
minimum-cost flow algorithms apply. For complexes embedded in $\mathbb{R}^{d+1}$ and
cycles $z$, SFN is total variation minimization with $L^1$ fidelity of the winding
number of $z$ on the dual graph, with the voids as nodes of fixed value, a simplicial
counterpart of a theorem of Morgan and Vixie; by Hochbaum's threshold theorem, an
optimal homologous cycle is a sum of at most $\beta_d$ nested minimum cuts weighted by
the gaps between the winding numbers around the voids. Finally, we relate this network
to an earlier one that attaches the voids to a source or a sink according to the sign
of the winding number, and give conditions under which the two agree.
\end{abstract}

\tableofcontents

\section{Introduction}\label{sec:intro}

\begin{figure}[t]
  \centering
  \includegraphics[width=\textwidth]{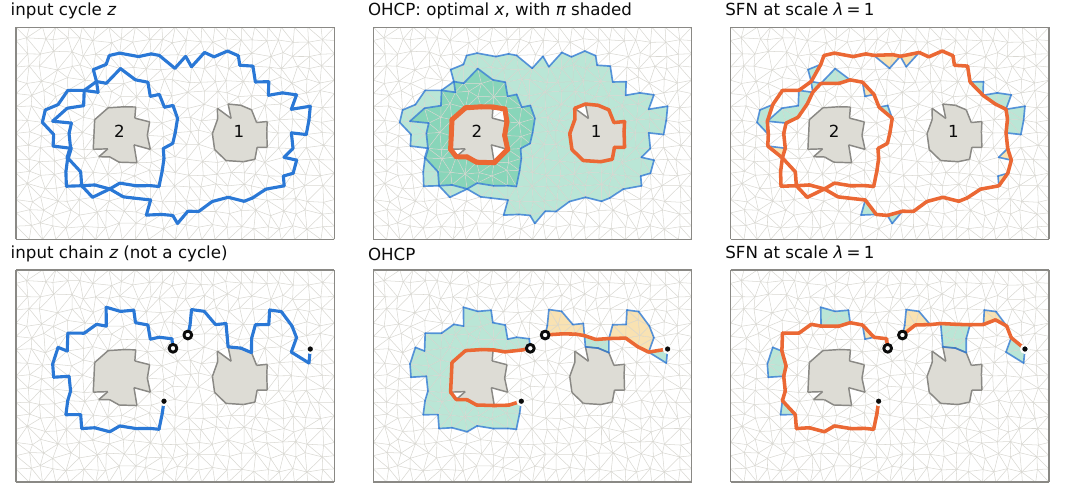}
  \caption{Top: a $1$-cycle $z$ in a planar complex with two holes (grey); the numbers
  are the winding numbers of $z$ around them. Its optimal homologous cycle $x$ is the sum
  of two nested cuts (Corollary~\ref{cor:ohcp}): the cut that separates both holes from
  the outside (both loops) and the cut around the hole of winding number $2$ (thick loop,
  counted twice). The shading shows $\pi$ (darker: $\pi=2$; orange: $\pi<0$); at a
  positive scale the optimal $\pi$ is smaller. Bottom: the same for a chain $z$ that is
  not a cycle; $x$ keeps the endpoints of $z$ (marked).}
  \label{fig:examples}
\end{figure}

Let $K$ be a finite simplicial complex of dimension $d+1$ with non-negative integer
weights $c_e$ on its $d$-simplices and $\alpha_\tau$ on its $(d+1)$-simplices, and let
$z$ be a $d$-chain of $K$ with integer coefficients. We study the problem
\begin{equation}\label{eq:msfn}
  \FNa(z)=\min\bigl\{\,\norm{x}_c+\norm{\pi}_\alpha \;:\; x=z-\bd\pi,\ \pi\in C_{d+1}(K;\integer)\,\bigr\},
\end{equation}
where $\norm{x}_c=\sum_e c_e\abs{x(e)}$ and $\norm{\pi}_\alpha=\sum_\tau\alpha_\tau\abs{\pi(\tau)}$.
A pair $(x,\pi)$ with $x=z-\bd\pi$ is a \emph{decomposition} of $z$: the input is split
into a chain $x$ and the boundary of a chain $\pi$, at the price of the weight of $x$
plus the \emph{volume term} $\norm{\pi}_\alpha$. With $c$ the $d$-volumes and
$\alpha=\lambda\vol$, a scale $\lambda\ge0$ times the $(d+1)$-volumes (both assumed rational
and scaled to integers, Proposition~\ref{prop:scale}), $\FNa(z)$ is the
\emph{simplicial flat norm} (SFN) of $z$ at scale $\lambda$, introduced as the multiscale
simplicial flat norm in \cite{IbKrVi2013}, a discretization of
the flat norm of geometric measure theory \cite{Federer1969,MoVi2007aaa}. For $\alpha=0$ the
volume term is absent and \eqref{eq:msfn} is the \emph{optimal homologous chain problem}
(OHCP) \cite{DeHiKr2011}: find a minimum-weight chain $x$ homologous to $z$; for a cycle
$z$ it is the optimal homologous cycle problem.
Figure~\ref{fig:examples} shows both problems for a cycle and for a chain that is not a
cycle.

Both problems are integer programs, and in general they are NP-hard: OHCP for
coefficients in $\ZZ_2$ \cite{ChFr2011} and, even in codimension one, in $\integer$
\cite[Thm~1.4]{DuHi2011socg}, and hence SFN \cite{IbKrVi2013}. Dey, Hirani and Krishnamoorthy \cite{DeHiKr2011} discovered that integer
coefficients make a large class of instances tractable: if the boundary matrix
$[\bd_{d+1}]$ is totally unimodular, then OHCP is a linear program with integral optimal
solutions. This is the case, in particular, when $K$ triangulates an orientable
$(d+1)$-manifold or is a $(d+1)$-complex embedded in $\real^{d+1}$. Ibrahim,
Krishnamoorthy and Vixie \cite{IbKrVi2013} extended the result to SFN. The resulting
algorithms call a general linear programming solver, and the optimal solutions come
without a description of their shape.

For orientable weak pseudomanifolds, which include both cases, the linear programs
have more structure: they are network flow problems. For the cycle problem on
orientable manifolds this goes back to Sullivan \cite{Su1990thesis}. We make the structure
explicit for both problems and for a larger class of complexes than Sullivan's, and we
work out the dictionary between the complex and the
network (Table~\ref{tab:dictionary}). Let $n$ and $m$ be the numbers of $(d+1)$- and
$d$-simplices of $K$.

\begin{enumerate}[itemsep=0in]
\item \emph{Reduction (Theorem~\ref{thm:reduction}).}
Suppose that every $d$-simplex of $K$ has at most two $(d+1)$-cofaces and that the
$(d+1)$-simplices can be oriented so that two cofaces induce opposite orientations on
their common face. Then for every integral $d$-chain $z$, cycle or not, $-\FNa(z)$ is
the minimum cost of a circulation in a network $G^\alpha(K)$ with $n+1$ nodes: the dual
graph of $K$, in which the $d$-simplices are the arcs, $c$ gives the capacities and $z$
the costs, with one extra node $\onode$ for everything outside $K$ and one arc of
capacity $\alpha_\tau$ between $\onode$ and each $(d+1)$-simplex $\tau$. The network has
no sources and no sinks. An optimal $\pi$ is a vector of node potentials of an optimal
circulation, and $x$ is the vector of its reduced costs.
\item \emph{Running time (Corollary~\ref{cor:time}).}
With the minimum-cost flow algorithm of Chen, Kyng, Liu, Peng, Probst Gutenberg and
Sachdeva \cite{ChKyLiPePrSa2022focs}, an optimal decomposition is computed in
$(dn)^{1+o(1)}$ time with high probability if the weights and the coefficients of $z$
are polynomially bounded and every $d$-simplex has a coface (otherwise the other
$d$-simplices are removed first, in $O(m)$ time).
\item \emph{Reading the network (Section~\ref{sec:embedded}).}
Let $K$ be embedded in $\real^{d+1}$ and let $z$ be a cycle. The components of the
complement of $K$ are its \emph{voids}, and $z$ has a winding number $w_z$ around every
$(d+1)$-simplex and every void. For OHCP the cost of a circulation is then paid at the
voids only: a unit of flow from a void $\nu$ to a void $\nu'$ costs $w_z(\nu')-w_z(\nu)$
(Lemma~\ref{lem:cost}). The substitution $\varphi=w_z-\pi$ turns SFN into total
variation minimization with $L^1$ fidelity for the function $w_z$ on the dual graph,
with prescribed values on the voids (Proposition~\ref{prop:tv}). This is the simplicial
counterpart, for cycles in arbitrary homology classes of complexes with holes, of the
theorem of Morgan and Vixie \cite{MoVi2007aaa} that $L^1$TV computes the flat norm of
boundaries.
\item \emph{Structure (Theorem~\ref{thm:cuts}, Corollary~\ref{cor:ohcp}).}
The threshold decomposition of total variation with convex fidelity on graphs
\cite{Hochbaum2001jacm,DaSi2006jmiv} therefore applies: $\FNa(z)$ is a sum of minimum $s$--$t$
cut values, one for each level of $w_z$. For OHCP the minimum weight of a cycle
homologous to $z$ equals $\sum_i\gamma_i\kappa_i$, where the $\gamma_i$ are the gaps between
consecutive distinct winding numbers of $z$ around the voids and the $\kappa_i$ are the
capacities of nested minimum cuts that separate the voids of large winding number from
those of small winding number. There are at most $\beta_d$ such cuts, and the sum of
the cut cycles with multiplicities $\gamma_i$ is an optimal homologous cycle
(Figure~\ref{fig:examples}, top).
\item \emph{Optimality conditions (Proposition~\ref{thm:optimality}, Theorem~\ref{thm:optimality-embedded}).}
The classical negative-cycle, reduced-cost and complementary-slackness conditions of
minimum-cost flow \cite{AhMaOr1993ph} hold on $G^\alpha(K)$ as they stand. For OHCP on an embedded complex and a cycle $z$
they read: a circulation is optimal if and only if no path of residual arcs leads from
a void to a void of smaller winding number.
\item \emph{The earlier network (Section~\ref{sec:earlier}).}
The network of \cite{Lyman2024} attaches each void to a source or to a sink according
to the sign of the winding number of $z$ around it. With every void attached to both,
it is $G^\alpha(K)$ (Theorem~\ref{thm:transit}). As defined, it computes a relaxation of
\eqref{eq:msfn} in which the winding number of $x$ may go up at the source voids and
down at the sink voids. For OHCP it is exact if the positive winding numbers around
the voids are all equal and the negative ones are all equal, for SFN under one more
condition on the winding numbers around the $(d+1)$-simplices, and it can fail
otherwise (Theorem~\ref{thm:sign}).
\end{enumerate}

\paragraph{Relation to previous work.}
Flow dualities for chains of codimension one have a long history. Sullivan
\cite[\S2.1]{Su1990thesis} set up the discrete minimal surface problem as a minimum-cost
circulation on the dual graph of a cell decomposition of an orientable manifold, with
the homology class fixed by an initial surface, worked it out in $\real^{d+1}$, and
merged all cells outside a region into one node; see also \cite{Grady2010pami}, and
\cite{KiGo2004tr} for a variant solved by minimum cuts. For $d=1$, Chambers, Erickson and
Nayyeri \cite{ChErNa2012sicomp} compute minimum-cost circulations in a prescribed real or
integer homology class of a graph on a closed orientable surface in near-linear time
for fixed genus; their homological max-flow/min-cut theorem \cite[Thm~4.3]{ChErNa2012sicomp}
is, in dual form, the OHCP case of Theorem~\ref{thm:reduction}(a) for $d=1$ on closed
orientable surfaces. Morell, Seidel and Weltge \cite{MoSeWe2021soda} study the variant with
non-negative circulations, and Maxwell and Nayyeri \cite{MaNa2021} show that for
$d$-complexes embedded in $\real^{d+1}$ a minimum cut with real coefficients is dual to
a minimum-cost circulation in the dual graph. With $\ZZ_2$ coefficients, minimum cuts in
dual graphs of embedded complexes and of weak pseudomanifolds yield minimal non-bounding
and minimal persistent cycles \cite{ChFr2011,DeHoMa2020soda}. On the side of the flat norm,
total variation with convex (in particular $L^1$) fidelity and integer values on an
arbitrary graph is minimized exactly by a family of nested minimum cuts, or by one
parametric maximum flow \cite{Hochbaum2001jacm,DaSi2006jmiv,ChDa2009,GoYi2009sisc}; its continuum
counterpart is the level-set formulation of \cite{ChEs2005siap}. By \cite{MoVi2007aaa} $L^1$TV
computes the flat norm of boundaries of shapes, and on pixel grids one minimum cut gives
the flat norm of a binary shape \cite{Vietal2010}; for simplicial complexes the flat
norm has been computed by linear programming \cite{IbKrVi2013} and, for embedded complexes,
by a flow formulation \cite{Lyman2024}.

\paragraph{What is known and what we add.}
In codimension one, the transpose of the boundary matrix of an orientable weak
pseudomanifold is the incidence matrix of its dual graph with one node deleted. This
structure is classical: it underlies Sullivan's formulation above and the proof of total
unimodularity for orientable manifolds in \cite[Thm~4.1]{DeHiKr2011}, and with $\ZZ_2$
coefficients dual graphs with such an extra node appear in
\cite{BoMaNa2020,DeHoMa2020soda,Ma2021}. For $d=1$, \cite{ChErFoNa2019} note that
homology localization with real or integer coefficients is a minimum-cost flow problem
and attribute higher-dimensional analogues on orientable manifolds to
\cite{Su1990thesis,DeHiKr2011}. Dunfield and Hirani \cite[\S2.7]{DuHi2011socg} ask whether
network-flow methods also prove their polynomial-time result for the optimal bounding
chain problem on complexes that are relatively torsion-free \cite[Cor.~2.5]{DuHi2011socg},
which goes through OHCP for a chain with the given boundary. For weak pseudomanifolds,
whose boundary matrix is totally unimodular exactly when they are orientable
(Proposition~\ref{prop:tu}), Theorem~\ref{thm:reduction} gives such a network; for
other complexes the question remains open (Section~\ref{sec:discussion}).

What this paper adds is a synthesis of these pieces: Theorem~\ref{thm:reduction} as one
statement for OHCP and SFN, for every integral chain on orientable weak
pseudomanifolds, with the volume term as one arc per $(d+1)$-simplex
\cite[Thm~9.9]{AhMaOr1993ph} and the optimal chains read off from node potentials;
Proposition~\ref{prop:tv} and the structure it gives (Theorem~\ref{thm:cuts} for cycles
in every homology class, Corollary~\ref{cor:ohcp}), since on embedded complexes SFN is
an instance of the graph problem of \cite{Hochbaum2001jacm,DaSi2006jmiv} with the voids as nodes
of prescribed value; the dictionary of Table~\ref{tab:dictionary} with
Sections~\ref{sec:embedded} and~\ref{sec:puncture}; and the analysis of the earlier
flow formulation for embedded complexes \cite{Lyman2024}, in which the voids are
sources, sinks or transit nodes according to the sign of the winding number
(Section~\ref{sec:earlier}).

\section{Preliminaries}\label{sec:prelim}

\paragraph{Chains and homology.}
Throughout, $d\ge1$ and $K$ is a finite simplicial complex of dimension $d+1$ in which
every simplex has a fixed orientation. $K_i$ is the set of $i$-simplices, $m=\abs{K_d}$
and $n=\abs{K_{d+1}}$; the letters $e$ and $\tau$ stand for $d$- and $(d+1)$-simplices.
$C_i(K)=C_i(K;\integer)$ is the group of $i$-chains, and
$\bd=\bd_{d+1}\colon C_{d+1}(K)\to C_d(K)$ is the boundary map. A $d$-cochain is a
function $f\colon K_d\to\real$, with $f(x)=\sum_e f(e)\,x(e)$ for a chain $x$, and
$\cobd$ is the transpose of $\bd$: $(\cobd f)(\tau)=f(\bd\tau)$. We use only the
adjunction $f(\bd\pi)=(\cobd f)(\pi)$. Let $Z_d(K)$ be the group of
$d$-cycles (the $d$-chains with zero boundary), $B_d(K)=\bd\,C_{d+1}(K)$ the group of $d$-boundaries,
$H_d(K)=Z_d(K)/B_d(K)$ and $\beta_d=\operatorname{rank}H_d(K)$. Two $d$-chains are
\emph{homologous} if their difference lies in $B_d(K)$; they need not be cycles. A
$d$-cochain $p$ is a \emph{cocycle} if $\cobd p=0$ and a \emph{coboundary of $K$} if
$p=\rho\circ\bd_d$ for some integer-valued $(d-1)$-cochain $\rho$.

\paragraph{The setting.}
$K$ is a \emph{weak $(d+1)$-pseudomanifold} \cite{DeHoMa2020soda} if every $d$-simplex is a
face of at most two $(d+1)$-simplices, and it is \emph{orientable} if the
$(d+1)$-simplices can be oriented so that $(\bd\tau)(e)=-(\bd\tau')(e)$ whenever
$\tau\ne\tau'$ share the face $e$. We fix such an orientation. Nothing else is assumed:
$K$ need not be \emph{pure} (every simplex a face of a $(d+1)$-simplex) or connected,
and $d$-simplices with no coface are allowed.
Triangulated orientable $(d+1)$-manifolds, with or without boundary, are of this kind,
and so are all complexes linearly embedded in $\real^{d+1}$ \cite{DeHoMa2020soda}
(Proposition~\ref{prop:voids}(a)).

\paragraph{The dual graph and the flow network.}
The \emph{dual graph} $G(K)$ has node set $K_{d+1}\cup\{\onode\}$, where $\onode$ is the
\emph{outer node}, and one arc $e^*$ for every $e\in K_d$, from its tail $\tl(e)$ to its
head $\hd(e)$: the head is the coface $\tau$ of $e$ with $(\bd\tau)(e)=+1$, the tail is
the coface with $(\bd\tau)(e)=-1$, and a missing coface is replaced by $\onode$. With
the convention $\pi(\onode)=0$ we have, for every $\pi\in C_{d+1}(K)$ and $e\in K_d$,
\begin{equation}\label{eq:incidence}
  (\bd\pi)(e)=\pi(\hd(e))-\pi(\tl(e)) .
\end{equation}
So $[\bd]^{\mathsf T}$ is the node--arc incidence matrix of $G(K)$ without the row of
$\onode$. This is the classical duality between a complex and its dual graph; the node
$\onode$ plays the role of the node into which Sullivan merges all cells outside the
region of interest \cite[\S2.1]{Su1990thesis}. A $d$-cochain $f$ is a signed flow on $G(K)$,
positive values running along $e^*$ and negative values against it, and
$(\cobd f)(\tau)$ is the net inflow at $\tau$.

\begin{figure}[t]
  \centering
  \begin{minipage}[b]{0.27\textwidth}\centering
    \includegraphics[width=\linewidth]{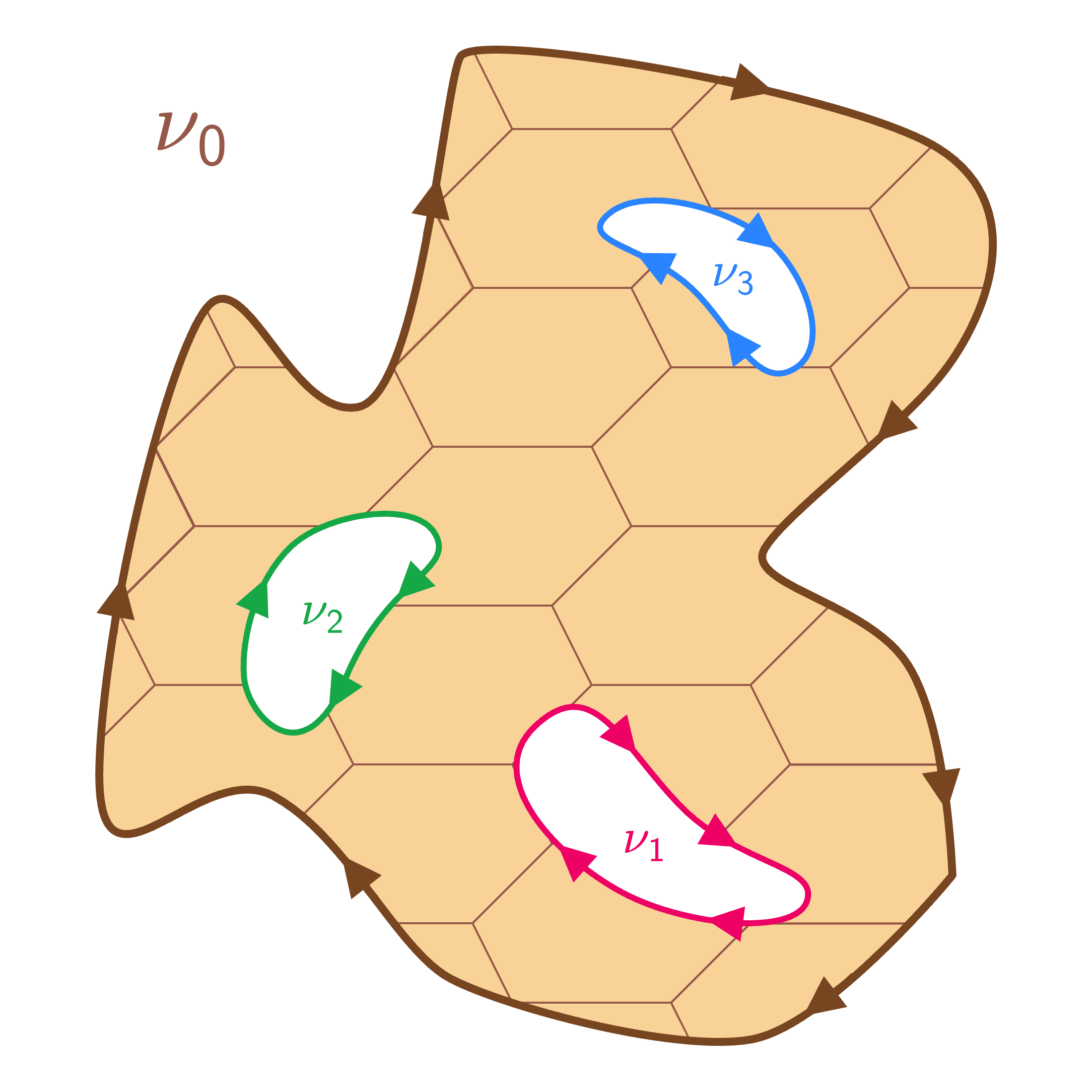}\\[-1pt]{\small (a)}
  \end{minipage}\hfill
  \begin{minipage}[b]{0.19\textwidth}\centering
    \includegraphics[width=\linewidth]{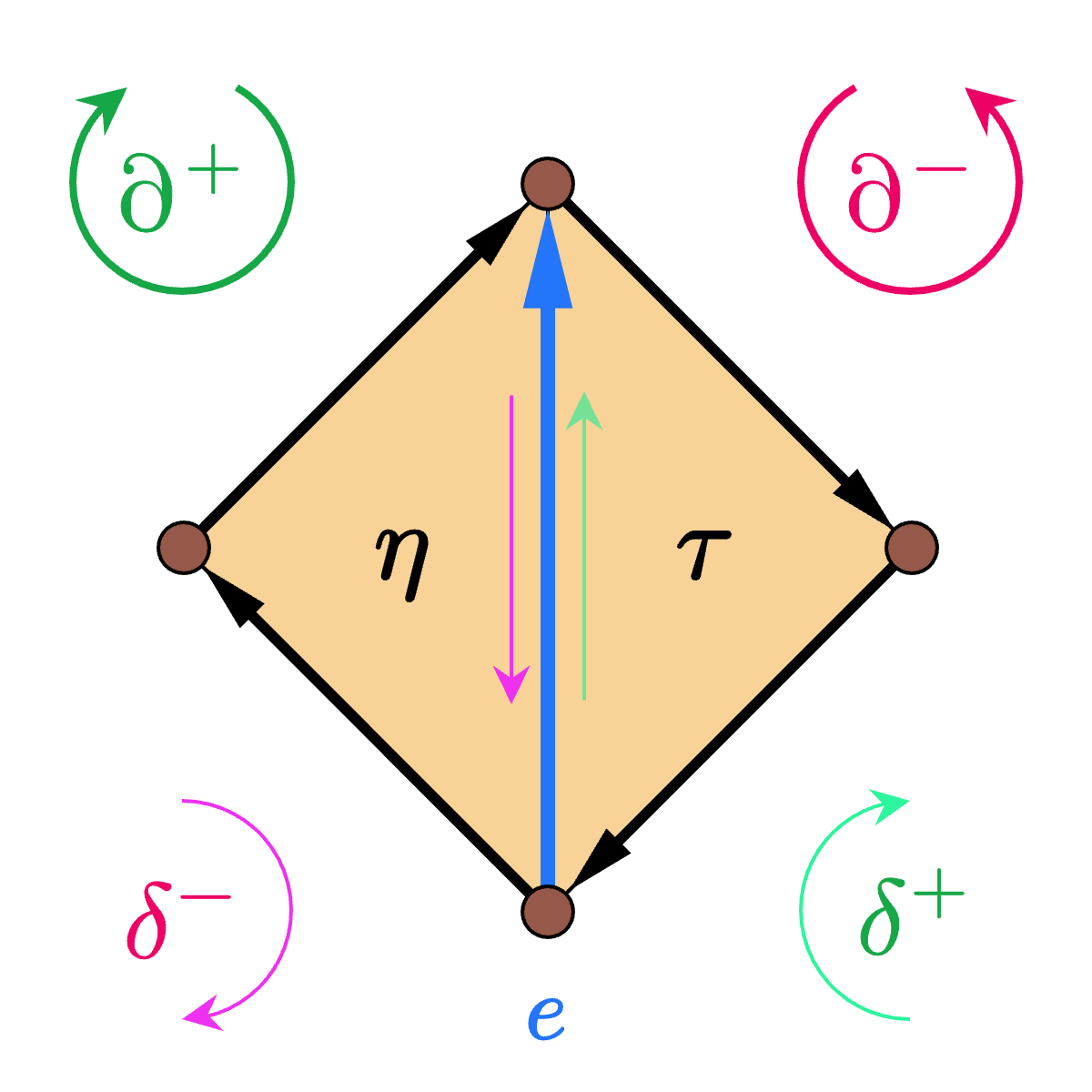}\\[-1pt]{\small (b)}
  \end{minipage}\hfill
  \begin{minipage}[b]{0.19\textwidth}\centering
    \includegraphics[width=\linewidth]{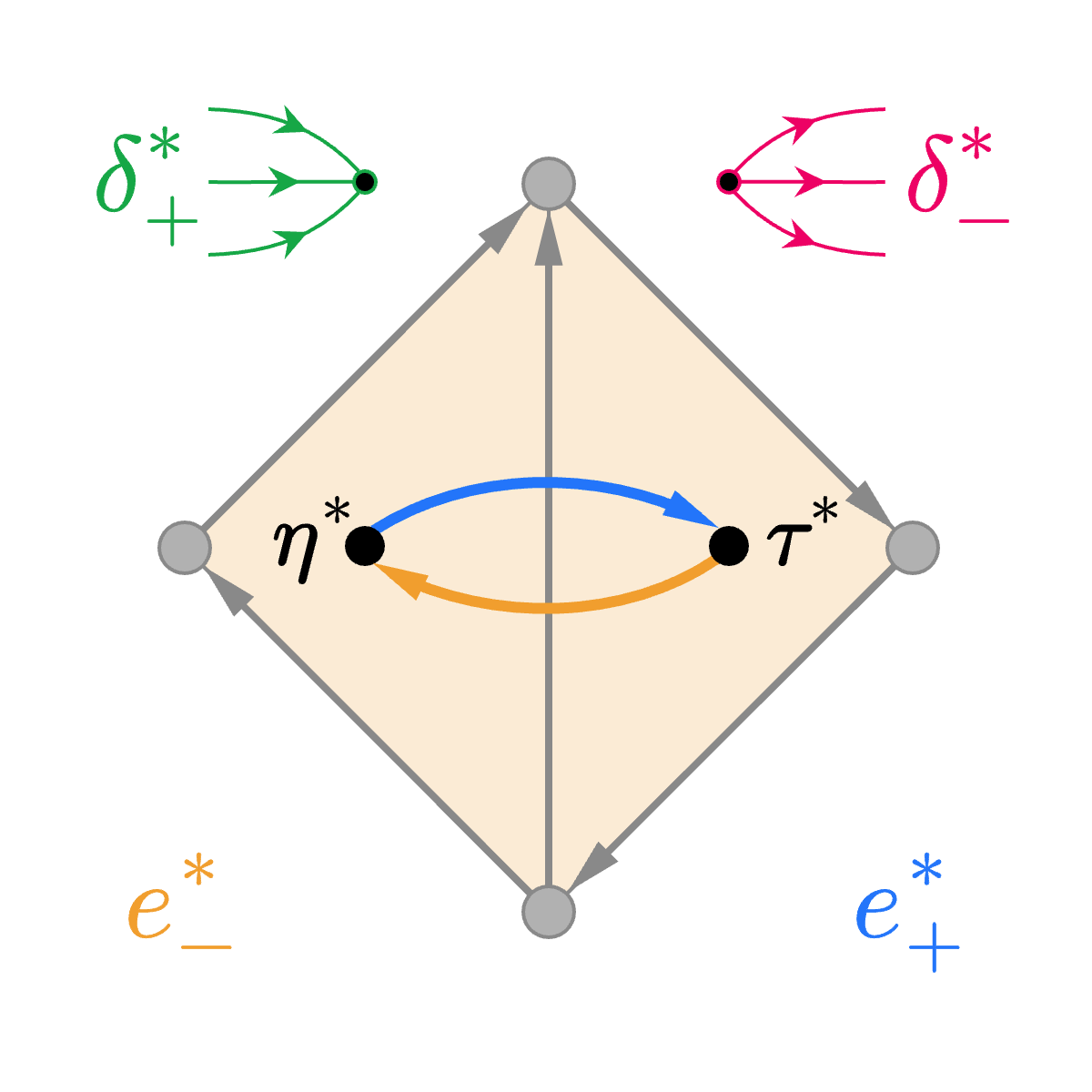}\\[-1pt]{\small (c)}
  \end{minipage}\hfill
  \begin{minipage}[b]{0.30\textwidth}\centering
    \includegraphics[width=\linewidth]{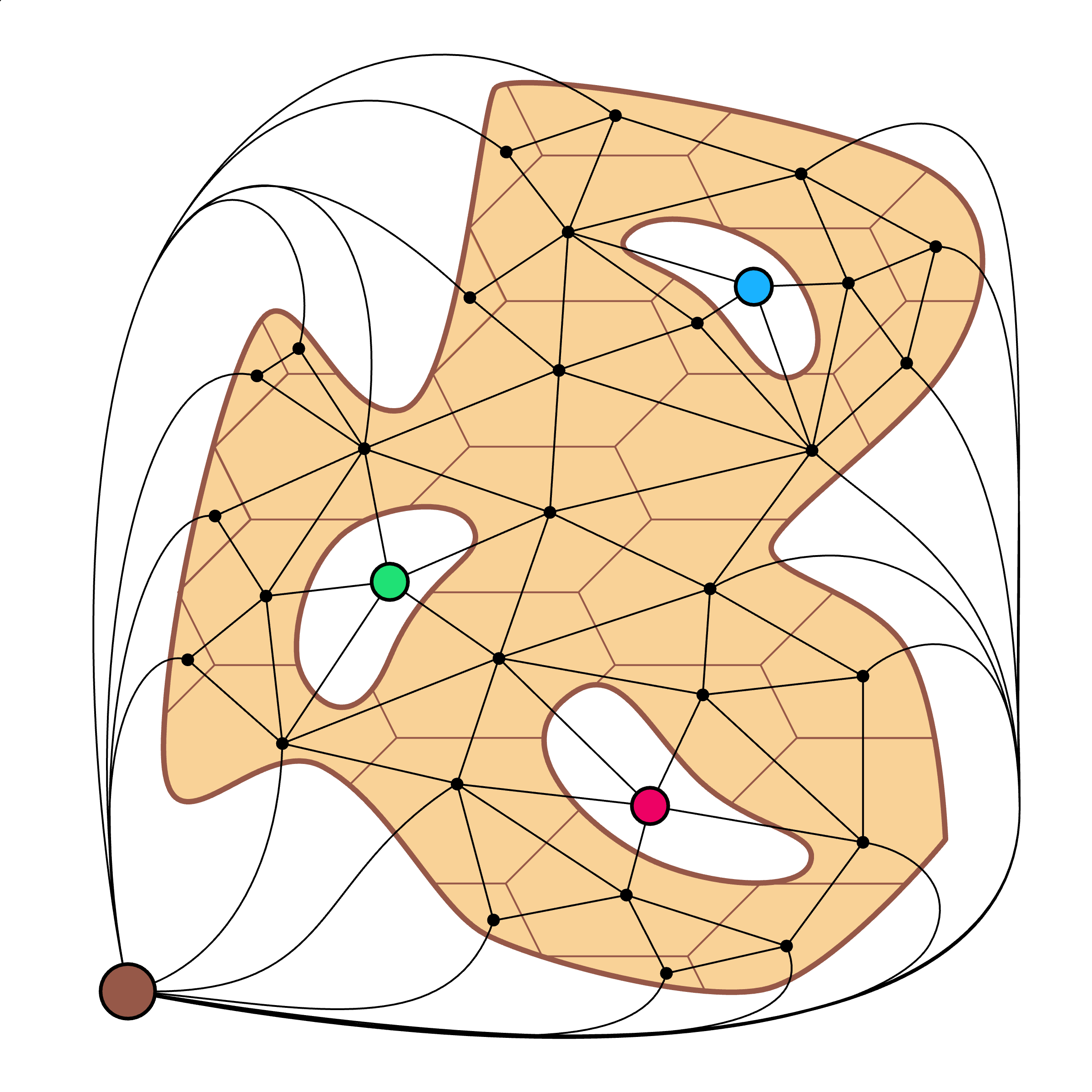}\\[-1pt]{\small (d)}
  \end{minipage}
  \caption{From a complex to its dual graph, for $d=1$. (a) A complex in the plane (its
  cells are drawn as polygons; the construction is the same) with three holes. (b) A
  $d$-simplex $e$ and its cofaces: the tail $\eta$ and the head $\tau$ of $e^*$; the
  cells are oriented clockwise. (c) The arc $e^*$ from $\eta$ to $\tau$ and its reverse.
  The labels in (b) and (c) are the notation of \cite{Lyman2024}: $\partial^+$ and
  $\partial^-$ mark the clockwise and the counterclockwise orientation, $\delta^+$ and
  $\delta^-$ the orientations that $\tau$ and $\eta$ induce on $e$, $e^*_+$ the arc from
  $\eta$ to $\tau$ and $e^*_-$ its reverse, and $\delta^*_+$, $\delta^*_-$ the arcs
  entering and leaving a node. (d) One node per cell and per component
  of the complement (colored): this is the graph $\bar G(K)$ of Section~\ref{sec:embedded},
  and identifying the four colored nodes gives the node $\onode$ of $G(K)$.}
  \label{fig:construction}
\end{figure}

\begin{figure}[t]
  \centering
  \includegraphics[width=\textwidth]{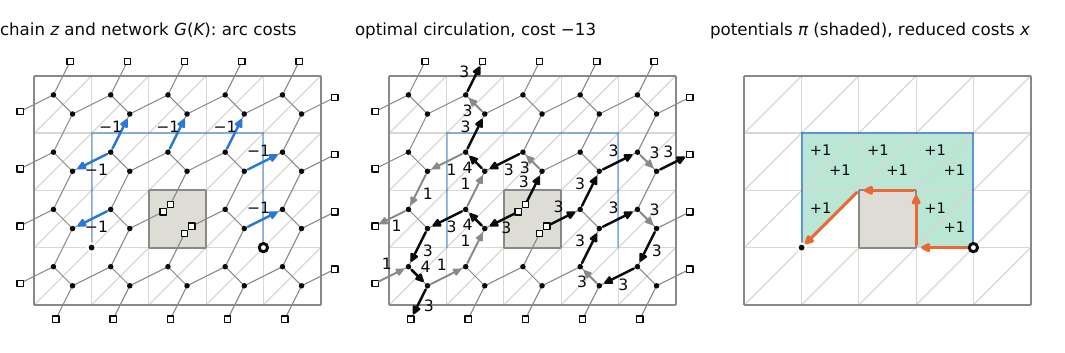}
  \caption{A complex with one hole (grey) and a path $z$ (blue). Left: the network
  $G(K)$; the squares are copies of the node $\onode$, and only the arcs across $z$ have
  non-zero cost (drawn in the direction of cost $-1$). Middle: an optimal circulation for
  capacities $3$ (axis-parallel edges) and $4$ (diagonals), with its flow values; black
  arcs are saturated. Right: the potentials $\pi$ (shaded: $\pi=1$) and the reduced costs
  $x$ (orange).}
  \label{fig:network}
\end{figure}

The \emph{flow network} $G^\alpha(K)$ is $G(K)$ with one \emph{area arc} $\areaarc{\tau}$
from $\onode$ to $\tau$ for every $\tau\in K_{d+1}$ (it carries the volume term; we
keep the name from $d=1$). A \emph{circulation} is a pair
$(f,g)$ of functions $f\colon K_d\to\real$ and $g\colon K_{d+1}\to\real$ with
$(\cobd f)(\tau)+g(\tau)=0$ for all $\tau$; conservation at $\onode$ follows. It is
\emph{feasible} if $\abs{f(e)}\le c_e$ and $\abs{g(\tau)}\le\alpha_\tau$, and its
\emph{cost} is $f(z)$. Written with non-negative flows, every arc becomes two opposite
arcs: $e^*$ an arc of cost $z(e)$ from $\tl(e)$ to $\hd(e)$ and an arc of cost $-z(e)$
back, both of capacity $c_e$, and $\areaarc{\tau}$ two arcs of cost $0$ and capacity
$\alpha_\tau$. This network has $n+1$ nodes and $2(m+n)$ arcs; for OHCP it is $G(K)$
with $2m$ arcs. A cochain $f$ is \emph{feasible} if $(f,-\cobd f)$ is a feasible
circulation. The \emph{residual network} of a feasible circulation $(f,g)$ consists of
the arcs on which the flow can still be increased: the arc from $\tl(e)$ to $\hd(e)$,
of cost $z(e)$, if $f(e)<c_e$; the arc from $\hd(e)$ to $\tl(e)$, of cost $-z(e)$, if
$f(e)>-c_e$; the arc from $\onode$ to $\tau$, of cost $0$, if $g(\tau)<\alpha_\tau$; and
the arc from $\tau$ to $\onode$, of cost $0$, if $g(\tau)>-\alpha_\tau$. A $d$-simplex
with no coface gives residual loops at $\onode$; a loop counts as a directed cycle. For
\emph{node potentials}
$p\colon K_{d+1}\cup\{\onode\}\to\real$, the \emph{reduced cost} of an arc from $u$ to
$v$ of cost $\ell$ is $\ell+p(u)-p(v)$. With this sign the potentials are distance
labels; they are the negatives of the potentials of \cite{AhMaOr1993ph}.
Table~\ref{tab:dictionary} lists the correspondence that the following
sections establish, Figure~\ref{fig:construction} shows the construction for $d=1$, and
Figure~\ref{fig:network} shows a small example.

\begin{table}[t]
\caption{The dictionary. The last three rows need $K$ embedded in $\real^{d+1}$ and a
cycle $z$ (Section~\ref{sec:embedded}).}\label{tab:dictionary}
\centering\small
\begin{tabular}{@{}p{0.37\textwidth}p{0.6\textwidth}@{}}
\hline
complex $K$, input chain $z$ & network $G^\alpha(K)$\\
\hline
$(d+1)$-simplex $\tau$; everything outside $K$ & node $\tau$; the outer node $\onode$\\
$d$-simplex $e$ with weight $c_e$ & two opposite arcs between the cofaces of $e$, capacity $c_e$\\
coefficient $z(e)$ & costs $z(e)$ and $-z(e)$ of these arcs\\
volume weight $\alpha_\tau$ & two opposite arcs between $\onode$ and $\tau$, capacity $\alpha_\tau$\\
$d$-cochain $f$; $\cobd f=0$ & signed flow; circulation of $G(K)$\\
$(d+1)$-chain $\pi$, with $x=z-\bd\pi$ & node potentials, $\pi(\onode)=0$; reduced costs\\
$(x,\pi)$ and $f$ optimal & complementary slackness (Theorem~\ref{thm:reduction}(b))\\
puncture in $\tau$ & area arc $\areaarc{\tau}$ (Proposition~\ref{prop:puncture})\\
\hline
void $\nu$ & node of $\bar G(K)$ on which the value $w_z(\nu)$ is prescribed (Proposition~\ref{prop:tv})\\
winding number $w_z$ & shift of potentials that moves the costs to the voids (Lemma~\ref{lem:cost})\\
superlevel set of $w_x$ & minimum $s$--$t$ cut (Theorem~\ref{thm:cuts})\\
\hline
\end{tabular}
\end{table}

\section{Reduction to minimum-cost circulation}\label{sec:reduction}

\begin{theorem}[Reduction]\label{thm:reduction}
Let $K$ be an orientable weak $(d+1)$-pseudomanifold with weights
$c\colon K_d\to\ZZ_{\ge 0}$ and $\alpha\colon K_{d+1}\to\ZZ_{\ge 0}$, and let
$z\in C_d(K;\integer)$ be any chain.
\begin{enumerate}
\item[\textup{(a)}] \textup{(Duality.)}
\[
  \FNa(z)=\max\bigl\{\,-f(z)\;:\; f\colon K_d\to\real,\ \abs{f(e)}\le c_e \text{ for all } e,\
  \abs{(\cobd f)(\tau)}\le\alpha_\tau \text{ for all } \tau\,\bigr\},
\]
and $-\FNa(z)$ is the minimum cost of a feasible circulation of $G^\alpha(K)$; the
maximum is attained by an integral $f$ and the minimum by an integral circulation.
\item[\textup{(b)}] \textup{(Optimality.)}
For $\pi\in C_{d+1}(K;\integer)$, $x=z-\bd\pi$ and a feasible $f$, the following are
equivalent: $(x,\pi)$ and $f$ are both optimal; $-f(z)=\norm{x}_c+\norm{\pi}_\alpha$;
for all $e\in K_d$ and $\tau\in K_{d+1}$,
\[
\begin{aligned}
  x(e)&>0 \;\Rightarrow\; f(e)=-c_e, &\qquad \pi(\tau)&>0 \;\Rightarrow\; (\cobd f)(\tau)=-\alpha_\tau,\\
  x(e)&<0 \;\Rightarrow\; f(e)=+c_e, &\qquad \pi(\tau)&<0 \;\Rightarrow\; (\cobd f)(\tau)=+\alpha_\tau .
\end{aligned}
\]
\item[\textup{(c)}] \textup{(Recovery.)}
Let $p\colon K_{d+1}\cup\{\onode\}\to\integer$ with $p(\onode)=0$ be node potentials
under which no residual arc of a minimum-cost circulation has negative reduced cost.
Then $\pi=p|_{K_{d+1}}$ and $x=z-\bd\pi$ form an optimal decomposition of $z$, and
$x(e)$ is the reduced cost of $e^*$. Such potentials exist.
\end{enumerate}
\end{theorem}

\begin{proof}
For every real $(d+1)$-chain $\pi$ with $x=z-\bd\pi$ and every feasible $f$, the
adjunction gives
\begin{equation}\label{eq:weak}
  -f(z)=-f(x)-(\cobd f)(\pi)
       =\sum_{e}-f(e)\,x(e)+\sum_{\tau}-(\cobd f)(\tau)\,\pi(\tau)
       \;\le\;\norm{x}_c+\norm{\pi}_\alpha ,
\end{equation}
with equality if and only if the four implications of (b) hold. Writing $x=x^+-x^-$
and $\pi=\pi^+-\pi^-$, the relaxation of \eqref{eq:msfn} to real $\pi$ is the linear
program
\[
  \min\bigl\{\,c\cdot(x^++x^-)+\alpha\cdot(\pi^++\pi^-) \;:\;
  [\bd](\pi^+-\pi^-)+x^+-x^-=z,\ \ x^\pm\ge 0,\ \pi^\pm\ge 0\,\bigr\},
\]
and its dual is $\max\{y\cdot z : \abs{y}\le c,\ \abs{[\bd]^{\mathsf T}y}\le\alpha\}$;
put $f=-y$. By \eqref{eq:incidence}, $[\bd]^{\mathsf T}$ is a row-submatrix of the
incidence matrix of a directed graph, hence totally unimodular \cite{Schrijver1986};
the same argument (the Heller--Tompkins criterion, as in
\cite[proof of Thm~4.1]{DeHiKr2011}) applies to orientable weak pseudomanifolds. So the constraint matrices of both programs are
totally unimodular. The first program is feasible ($\pi=0$, $x=z$) and has non-negative
variables and a non-negative objective; the feasible set of the second is a polytope
that contains $0$. Hence both attain their optima at vertices, and the vertices are
integral because $z$, $c$ and $\alpha$ are. Thus the relaxation has value $\FNa(z)$,
and the formula of (a) is linear programming duality. As \eqref{eq:weak} holds for
every decomposition and every feasible $f$, a pair attains equality if and only if
both are optimal, which is (b). The feasible cochains are exactly the $f$ of the maximum
in (a), and $f\mapsto(f,-\cobd f)$ is a bijection onto the feasible circulations of
$G^\alpha(K)$, which gives the rest of (a).
This is the standard reduction of a linear program with at most one $+1$ and one $-1$
in each column to a minimum-cost flow problem \cite[Thm~9.9]{AhMaOr1993ph}: the slack
variables $g$ are the area arcs, and the redundant constraint is the node $\onode$.
Written in the potentials $\pi$, SFN is an instance of the convex-cost dual network
flow problem, whose network has this extra node and these arcs \cite[\S2]{AhHoOr2003}.

For (c), by \eqref{eq:incidence} and $p(\onode)=0$, the four kinds of residual arcs
listed in Section~\ref{sec:prelim} have reduced costs $x(e)$, $-x(e)$, $-\pi(\tau)$ and
$\pi(\tau)$. If none of them is negative, then $x(e)>0$ forces
$f(e)=-c_e$, $x(e)<0$ forces $f(e)=c_e$, $\pi(\tau)>0$ forces $g(\tau)=\alpha_\tau$,
that is $(\cobd f)(\tau)=-\alpha_\tau$, and $\pi(\tau)<0$ forces
$(\cobd f)(\tau)=\alpha_\tau$. These are the conditions of (b), so $(x,\pi)$ is
optimal. (If a solver returns positive flow on both arcs of an opposite pair, the
residual network has further arcs, the hypothesis is stronger, and the argument is
unchanged.) Finally, the residual network of a minimum-cost circulation has no cycle of
negative cost \cite[Thm~9.1]{AhMaOr1993ph}, so shortest-path distances $\operatorname{dist}$ from
an auxiliary root, joined to every node by an arc of cost $0$, are well defined and
integral, as in \cite[Thm~3]{AhHoOr2003}, and $p=\operatorname{dist}-\operatorname{dist}(\onode)$
has the required property.
\end{proof}

Figure~\ref{fig:network} shows these objects for a path $z$ of weight $21$: the arcs of
negative cost cross $z$, an optimal circulation has cost $-13$, and the potentials,
which are $1$ on the triangles between $z$ and $x$ and $0$ elsewhere, give a path $x$ of
weight $13$ with the endpoints of $z$. Every edge of $x$ is crossed by a saturated arc,
as (b) requires.

\paragraph{No sources, no sinks, any chain.}
As in \cite{DeHiKr2011,IbKrVi2013}, the input need not be a cycle. It enters $G^\alpha(K)$
only through the arc costs, so no step of the proof needs $z$ to be a cycle, and nothing has to be enclosed by $z$: the circulation is
driven by the arcs of negative cost, which cross the $d$-simplices of $z$, and it is
limited by the capacities. On the side of the chains, $\bd\pi=z-x$ says that $\pi$
fills the region between $z$ and $x$; the pair $x=z$, $\pi=0$ is always a decomposition,
and $\bd_d x=\bd_d z$ for every decomposition, so $x$ keeps the boundary of $z$
(Figure~\ref{fig:examples}, bottom). A $d$-simplex with no coface is a loop at $\onode$:
it has $x(e)=z(e)$ in every decomposition and adds the constant $c_e\abs{z(e)}$ to both
sides of (a). For example, let $d=1$, let $K$ triangulate a disc and let $z$ be a path
from a vertex $u$ to a vertex $v$. The chains homologous to $z$ are the $1$-chains with
boundary $v-u$, so OHCP is the shortest-path problem; the circulations of $G(K)$ are the
cochains $f=\rho\circ\bd_1$ with $\rho\colon K_0\to\real$, with cost
$f(z)=\rho(v)-\rho(u)$, and (a) is the classical dual of the shortest-path problem.

\begin{figure}[t]
  \centering
  \includegraphics[width=\textwidth]{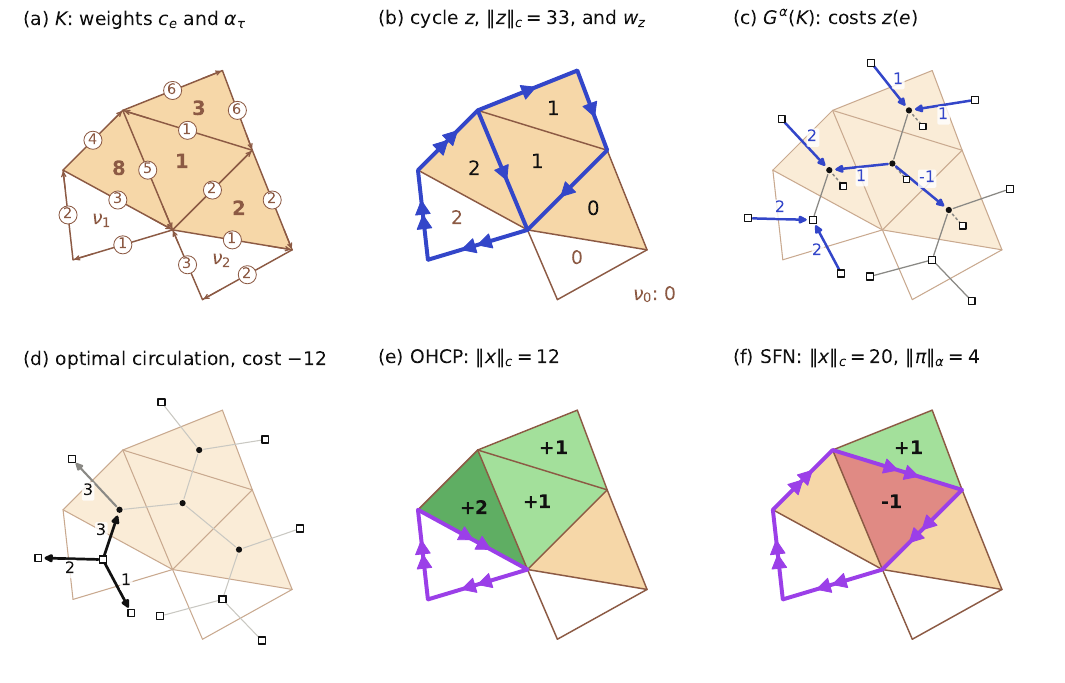}
  \caption{The example of the text; triangles are oriented clockwise. (a) The weights.
  (b) The cycle $z$ and its winding numbers (Section~\ref{sec:embedded}). (c) The network:
  squares are copies of the node $\onode$, dashed arcs are the area arcs, and the arcs
  across $z$ are labeled with their costs. (d) A minimum-cost circulation for OHCP with
  its flow values; black arcs are saturated. (e), (f) Optimal decompositions: the chain
  $x$ and the values of $\pi$.}
  \label{fig:example}
\end{figure}

\paragraph{An example.}
Figure~\ref{fig:example} shows a complex with four triangles and two holes $\nu_1$,
$\nu_2$, and a cycle $z$ of weight $33$ that runs twice around $\nu_1$. In $G^\alpha(K)$
the holes and the outside are the one node $\onode$, and the four edges with no coface
are loops at $\onode$. Only the arcs across $z$ have a non-zero cost. For OHCP a
minimum-cost circulation has cost $-12$: it saturates the two loops across $z$ (cost
$-6$) and sends three units from $\onode$ through one triangle and back to $\onode$
across $z$ (cost $-6$). The potentials $\pi$ take the values $2$, $1$, $1$ and $0$ on
the four triangles, and the reduced costs give the optimal chain $x$, which runs twice
around $\nu_1$ and has weight $2\,(1+2+3)=12$. With the weights $\alpha$ of panel (a),
the optimal decomposition has $\norm{x}_c=20$ and $\norm{\pi}_\alpha=4$, so
$\FNa(z)=24$. In the terms of Section~\ref{sec:embedded}, $z$ has winding numbers
$(0,2,0)$ around the outside and the two holes, and for OHCP the chain $x$ is twice the
minimum cut that separates $\nu_1$ from the other two (Corollary~\ref{cor:ohcp}).

\paragraph{The class of complexes.}
Theorem~\ref{thm:reduction} needs only that $[\bd]^{\mathsf T}$ is, up to signs of its
rows, part of the incidence matrix of a directed graph. Among weak pseudomanifolds this
is the same as total unimodularity of the boundary matrix, the hypothesis of
\cite{DeHiKr2011}:

\begin{proposition}[Total unimodularity and orientability]\label{prop:tu}
Let $K$ be a weak $(d+1)$-pseudomanifold. Then the boundary matrix $[\bd_{d+1}]$ is
totally unimodular if and only if $K$ is orientable.
\end{proposition}

\begin{proof}
Let $K$ be orientable. Reversing the orientation of a $(d+1)$-simplex multiplies a
column of $[\bd]$ by $-1$, so we may assume the orientation of the definition. Then
$[\bd]^{\mathsf T}$ is a row-submatrix of the incidence matrix of a directed graph, by
\eqref{eq:incidence}, and is totally unimodular; this is the argument of
\cite[proof of Thm~4.1]{DeHiKr2011}. Conversely, let $H$ be the graph with node set
$K_{d+1}$ in which $\tau$ and $\tau'$ are joined by an edge for every common $d$-face
$e$; call the edge \emph{even} if $(\bd\tau)(e)=-(\bd\tau')(e)$ and \emph{odd}
otherwise. Reversing the orientation of $\tau$ changes the parity of all edges at
$\tau$, so it does not change the parity of the number of odd edges on a cycle of $H$.
Hence, if $K$ is orientable, every cycle of $H$ has an even number of odd edges.
Conversely, fix a spanning forest of $H$ and make its edges even by reversals; if every
fundamental cycle of the forest has an even number of odd edges, then every other edge
is even as well, and $K$ is orientable. So if $K$ is not orientable, some fundamental
cycle, which is simple, has an odd number of odd edges; write it as
$\tau_1,e_1,\tau_2,\dots,\tau_k,e_k,\tau_1$. Two
$(d+1)$-simplices share at most one $d$-face, so $k\ge3$, and the cofaces of $e_i$ are
exactly $\tau_i$ and $\tau_{i+1}$. The $k\times k$ submatrix of $[\bd]$ with rows
$e_1,\dots,e_k$ and columns $\tau_1,\dots,\tau_k$ therefore has the entries
$a_i=(\bd\tau_i)(e_i)$ and $b_i=(\bd\tau_{i+1})(e_i)$, all $\pm1$, and zeros elsewhere.
Its determinant is $\prod_ia_i+(-1)^{k+1}\prod_ib_i$. The edge $e_i$ is odd if and only
if $a_ib_i=1$, so $\prod_ia_ib_i=(-1)^{k-r}$ with $r$ the number of odd edges, and the
determinant equals $\prod_ia_i\,(1-(-1)^{r})=\pm2$. This is the obstruction of
\cite[Lemma~5.12, Remark~5.14]{DeHiKr2011}.
\end{proof}

So Theorem~\ref{thm:reduction} applies to exactly the weak pseudomanifolds covered by
\cite{DeHiKr2011}. The class of complexes with a totally unimodular boundary matrix is
larger (it contains, for example, three triangles that share an edge), and for these
$[\bd]^{\mathsf T}$ is in general not an incidence matrix.

\begin{corollary}[Running time]\label{cor:time}
Let $N_w=\max\{2,\norm{c}_\infty,\norm{\alpha}_\infty\}$ and
$N_z=\max\{2,\norm{z}_\infty\}$. In the setting of Theorem~\ref{thm:reduction}, the
value $\FNa(z)$, an optimal $f$ and an optimal decomposition $(x,\pi)$ can be computed
in $(m+n)^{1+o(1)}\log N_w\log N_z$ time with high probability, given the
incidences between the $d$- and $(d+1)$-simplices. After deleting the
$d$-simplices with no coface, in $O(m)$ time, $m\le(d+2)n$, and the bound is $(dn)^{1+o(1)}$ if $N_w$
and $N_z$ are polynomially bounded in $n$.
\end{corollary}

\begin{proof}
The network $G^\alpha(K)$ has $n+1$ nodes and $2(m+n)$ arcs, with integral capacities
at most $N_w$ and integral costs of absolute value at most $N_z$. A minimum-cost
circulation is computed within the stated time by \cite[Thm~1.1]{ChKyLiPePrSa2022focs}. Its
residual network has no negative cycle, so the potentials of
Theorem~\ref{thm:reduction}(c) are obtained from one single-source shortest-path
computation with negative weights \cite[Thm~1.1]{BeNaWu2022}.
\end{proof}

\begin{remark}[Earlier bounds]\label{rem:bounds}
Corollary~\ref{cor:time} is immediate from Theorem~\ref{thm:reduction} and the
algorithm of \cite{ChKyLiPePrSa2022focs}; the circulation can also be computed
deterministically \cite{BrChKyLiPePrSaSi2023}. Previously, polynomial bounds came from linear programming \cite{DeHiKr2011}, from
Sullivan's network for manifolds \cite{Su1990thesis}, from the observation that the dual of
the linear program of \cite{DeHiKr2011} is a minimum-cost flow problem
\cite[Thm~9.9]{AhMaOr1993ph}, and, for SFN, from the convex-cost dual network flow
algorithm of \cite{AhHoOr2003}. For $d=1$ faster algorithms are known: see
\cite{ChErNa2012sicomp} for closed orientable surfaces, and for $K\subset\real^2$, where
$G(K)$ is a planar graph plus one node, the minimum-cost flow algorithm of
\cite{DoGaGoLePeSaYe2022}, which extends from planar graphs to separable classes of
graphs such as this one. An almost-linear bound for embedded complexes is stated in
\cite{Lyman2024}; we are not aware of an earlier one for $d\ge2$ or for SFN.
\end{remark}

\begin{remark}[Non-negative flows]\label{rem:nonneg}
Solvers work with non-negative flows, on the network of Section~\ref{sec:prelim} in
which every arc of $G^\alpha(K)$ is replaced by two opposite arcs
\cite[p.~314]{AhMaOr1993ph}. A signed circulation $(f,g)$ corresponds to the
non-negative flows $\max\{f,0\}$, $\max\{-f,0\}$, $\max\{g,0\}$, $\max\{-g,0\}$ on these
arcs, and the two networks have the same optimal values. The model with coefficients
in the semiring $\integer_{\ge0}$ of \cite{Lyman2024} is this arc doubling; no homology
with semiring coefficients is needed for it.
\end{remark}

\paragraph{Scales and bounding chains.}
For a pair of weights $(c,\alpha)$ write $\FN_{(c,\alpha)}(z)$ for the value of
\eqref{eq:msfn}. The simplicial flat norm at scale $\lambda$ has $\alpha=\lambda\vol$
with integral volume weights $\vol\colon K_{d+1}\to\integer_{\ge0}$.

\begin{proposition}[Scales and bounding chains]\label{prop:scale}
Let $K$, $c$ and $z$ be as in Theorem~\ref{thm:reduction}.
\begin{enumerate}
\item[\textup{(a)}] For a rational scale $\lambda=r/q$ with integers $r\ge0$, $q\ge1$,
$q\,\FN_{(c,\lambda\vol)}(z)=\FN_{(qc,\,r\vol)}(z)$, with the same optimal
decompositions. So integral weights suffice, and for $\lambda=1/\Lambda$ with an
integer $\Lambda\ge1$ the network has capacities $\Lambda c$ and $\vol$.
\item[\textup{(b)}] On the rational scales $\lambda\ge0$ the function
$\lambda\mapsto\FN_{(c,\lambda\vol)}(z)$ is non-decreasing, concave and piecewise
linear. Its value at $\lambda=0$ is the value of OHCP, and if $\vol>0$ it equals
$\norm{z}_c$ for $\lambda\ge\norm{z}_c/\min_\tau\vol_\tau$.
\item[\textup{(c)}] Let $z$ be a boundary and $c>0$, and let
$\operatorname{obc}(z)=\min\{\norm{\pi}_{\vol}:\pi\in C_{d+1}(K),\ \bd\pi=z\}$ be the value of the
optimal bounding chain problem \cite{DuHi2011socg,Su1990thesis}. Then
$\operatorname{obc}(z)=\FN_{(\Lambda c,\vol)}(z)$ for every integer $\Lambda>\operatorname{obc}(z)/\min_ec_e$, and
the optimal decompositions for such $\Lambda$ are the pairs $(0,\pi)$ with $\pi$ an
optimal bounding chain.
\end{enumerate}
\end{proposition}

\begin{proof}
(a) Multiply the objective by $q$. (b) By (a) and Theorem~\ref{thm:reduction} the value is that
of the linear relaxation, whose feasible polyhedron does not depend on $\lambda$ and
whose objective is non-negative. So the value is the minimum, over the finitely many
vertices $(x,\pi)$ of this polyhedron, of the functions
$\norm{x}_c+\lambda\norm{\pi}_{\vol}$, which are affine and non-decreasing in
$\lambda$. At $\lambda=0$ the volume term is absent. An integral $\pi\ne0$ costs at
least $\lambda\min_\tau\vol_\tau$, and $\pi=0$ costs $\norm{z}_c$; since an integral
optimal $\pi$ exists, the last claim follows. (c) Let $\Lambda>\operatorname{obc}(z)/\min_ec_e$. A
decomposition $(0,\pi)$ costs $\norm{\pi}_{\vol}\ge\operatorname{obc}(z)$, with equality for an
optimal bounding chain, and a decomposition with an integral $x\ne0$ costs at least
$\Lambda\min_ec_e>\operatorname{obc}(z)$.
\end{proof}

By (a) and (c), for a boundary $z$ and $c>0$ we have
$\FN_{(c,\lambda\vol)}(z)=\lambda\,\operatorname{obc}(z)$ for $\lambda=1/\Lambda$ and every integer
$\Lambda>\operatorname{obc}(z)/\min_ec_e$: the optimal bounding chain problem is the limit of small
scales, whereas the scale $\lambda=0$ is OHCP, with value $0$ for a boundary. So the
network of Theorem~\ref{thm:reduction} with capacities $\Lambda c$ and $\vol$, for such
a $\Lambda$, solves the bounding chain problem.

\section{Optimality conditions}\label{sec:optimality}

Since $G^\alpha(K)$ is an ordinary flow network, the negative-cycle, reduced-cost and
complementary-slackness optimality conditions of minimum-cost flow
\cite[Thms~9.1, 9.3, 9.4]{AhMaOr1993ph} apply to it, with the sign of the potentials
fixed in Section~\ref{sec:prelim}. We state them for chains and cochains. The reading
of node potentials as bounding chains, of reduced costs as homologous chains and of the
conditions of Theorem~\ref{thm:reduction}(b) as orthogonality conditions is Sullivan's
\cite[\S2.1]{Su1990thesis}; for surface graphs see \cite[Lemma~3.1, Thm~4.3]{ChErNa2012sicomp}.

\begin{proposition}[Optimality conditions; {\cite[Thms~9.1, 9.3, 9.4]{AhMaOr1993ph}}]\label{thm:optimality}
In the setting of Theorem~\ref{thm:reduction}, let $(f,g)$ be a feasible circulation of
$G^\alpha(K)$. The following are equivalent.
\begin{enumerate}
\item[\textup{(i)}] $(f,g)$ has minimum cost, that is, $-f(z)=\FNa(z)$.
\item[\textup{(ii)}] The residual network of $(f,g)$ has no directed cycle of negative
cost.
\item[\textup{(iii)}] There are potentials $p\colon K_{d+1}\cup\{\onode\}\to\integer$
with $p(\onode)=0$ under which every residual arc of $(f,g)$ has non-negative reduced
cost.
\end{enumerate}
If $p$ is as in \textup{(iii)}, then $\pi=p|_{K_{d+1}}$ and $x=z-\bd\pi$ form an optimal
decomposition of $z$, and the reduced costs of the residual arcs are $x(e)$, $-x(e)$,
$-\pi(\tau)$ and $\pi(\tau)$. Conversely, if $(f,g)$ has minimum cost, then every
optimal decomposition $(x,\pi)$ gives potentials $p=\pi$ as in \textup{(iii)}.
\end{proposition}

\begin{proof}
(i)$\Rightarrow$(ii): every arc of a residual cycle has positive residual capacity, so
a small positive amount of flow can be sent around the cycle; this changes the cost by
that amount times the cost of the cycle. (ii)$\Rightarrow$(iii): without negative
cycles, shortest-path distances $\operatorname{dist}$ in the residual network from an
auxiliary root, joined to every node by an arc of cost $0$, are well defined and
integral, and $p=\operatorname{dist}-\operatorname{dist}(\onode)$ satisfies
$p(v)\le p(u)+\ell$ on every residual arc from $u$ to $v$ of cost $\ell$.
(iii)$\Rightarrow$(i) and the statement on $(x,\pi)$: this is the proof of
Theorem~\ref{thm:reduction}(c), which uses the minimality of the circulation only for
the existence of $p$. For the converse, let $(x,\pi)$ be an optimal decomposition and
$(f,g)$ a minimum-cost circulation. By Theorem~\ref{thm:reduction}(b), $x(e)<0$ implies
$f(e)=c_e$, so the residual arc from $\tl(e)$ to $\hd(e)$, which exists only if
$f(e)<c_e$, has reduced cost $x(e)\ge0$; the other three kinds of residual arcs are
treated in the same way.
\end{proof}

In the network with two opposite arcs for every arc of $G^\alpha(K)$, condition (iii)
takes the form of \cite[Thm~9.4]{AhMaOr1993ph}: a feasible non-negative flow is optimal
if and only if for some $\pi\in C_{d+1}(K)$ every arc with flow $\phi$, capacity $u$ and
reduced cost $r$ under $p=\pi$ satisfies $\phi=0$ if $r>0$, $\phi=u$ if $r<0$, and $r=0$
if $0<\phi<u$. Nothing stronger holds: the implications of
Theorem~\ref{thm:reduction}(b) cannot be reversed, because an optimal $f$ may saturate
arcs with $x(e)=0$. For example, let $K$ consist of one triangle $\tau$ with
$\bd\tau=e_1+e_2+e_3$, let $z=\bd\tau$, $c=1$ and $\alpha=0$ (OHCP). Then $\pi=\tau$,
$x=0$ is optimal with value $0$, and so is every cocycle $f$ with $\abs{f}\le1$; the
cocycle with $f(e_1)=1$, $f(e_2)=-1$ and $f(e_3)=0$ saturates $e_1$ and $e_2$, on which
$x$ vanishes.

\section{Embedded complexes: voids and winding numbers}\label{sec:embedded}

In this section $K$ is linearly embedded in $\real^{d+1}$ and its $(d+1)$-simplices are
oriented by a fixed orientation of $\real^{d+1}$. Nothing else is assumed; in
particular $K$ need not be pure or connected. The \emph{voids} of $K$ are the connected
components $\nu_0,\dots,\nu_\beta$ of $\real^{d+1}\setminus\abs{K}$, where $\nu_0$ is the
unbounded one; nothing is assumed about their topology or that of their boundaries. Let
$\cV$ be the set of voids and $\Cells=K_{d+1}\cup\cV$ the set of \emph{cells}. Every
$d$-simplex $e$ has a cell on each of its two sides: near an interior point of $e$,
each side of the hyperplane spanned by $e$ lies in a coface of $e$ or else in a void.
The graph $\bar G(K)$ has node set $\Cells$ and one arc $e^*$ per $d$-simplex, whose
head $\bhd(e)$ is the cell on the side on which a positively oriented $(d+1)$-simplex
$\tau$ has $(\bd\tau)(e)=+1$ and whose tail $\btl(e)$ is the cell on the other side
(Figure~\ref{fig:construction}(d)). For $w\colon\Cells\to\integer$ let
$(\bbd w)(e)=w(\bhd(e))-w(\btl(e))$, and let $\ind{U}$ be the indicator function of a
set $U$ of cells, $\ind{\sigma}$ that of a single cell. For a $d$-cochain $p$, the
number $p(\bbd\ind{\sigma})$ is the net inflow of $p$ at $\sigma$ in $\bar G(K)$.
Identifying all voids of $\bar G(K)$ yields $G(K)$, and $\bbd\pi=\bd\pi$ if $\pi$
vanishes on $\cV$.

The next proposition collects what we need about the voids. It is known in substance:
complexes embedded in $\real^{d+1}$ are weak pseudomanifolds \cite{DeHoMa2020soda}, the
number of voids is given by Alexander duality \cite[Cor.~3.45]{Hatcher2002online}, and for
$d$-complexes the description of $H_d$ by the boundaries of the voids is used in
\cite[\S5]{MaNa2021}. We give a proof that does not use duality and does not look at the
shape of the voids, because the same argument produces the winding number.

\begin{proposition}[Voids and homology]\label{prop:voids}
\begin{enumerate}
\item[\textup{(a)}] Two cofaces of a $d$-simplex lie on different sides of it and
induce opposite orientations on it. So $K$ is an orientable weak
$(d+1)$-pseudomanifold, and $\bhd(e)=\hd(e)$, $\btl(e)=\tl(e)$ wherever these cofaces
exist.
\item[\textup{(b)}] $\bar G(K)$ is connected, and $\bbd w$ is a $d$-cycle of $K$ for
every $w\colon\Cells\to\integer$.
\item[\textup{(c)}] For every $d$-cycle $z$ there is a unique
$w_z\colon\Cells\to\integer$ with $\bbd w_z=z$ and $w_z(\nu_0)=0$. The cycles
$\bbd\ind{\sigma}$, $\sigma\in\Cells\setminus\{\nu_0\}$, form a basis of $Z_d(K)$.
\item[\textup{(d)}] The map $z\mapsto(w_z(\nu_1),\dots,w_z(\nu_\beta))$ induces an
isomorphism $H_d(K)\to\integer^\beta$. So $\beta=\beta_d$, $K$ has $\beta_d+1$ voids, the classes of
the cycles $\bbd\ind{\nu}$ of any $\beta_d$ voids $\nu$ form a basis of $H_d(K)$, and
two $d$-cycles $z$, $z'$ are homologous if and only if $w_z=w_{z'}$ on $\cV$.
\end{enumerate}
\end{proposition}

\begin{proof}
(a) Two cofaces of $e$ lie on different sides of $e$, and the orientation of
$\real^{d+1}$ gives them opposite signs on $e$.

(b), (c) The complement of the $(d-1)$-skeleton of $K$ is connected, and a generic path
in it crosses $d$-simplices in their relative interiors, so $\bar G(K)$ is connected.
Hence $\bbd w=0$ only for constant $w$, which gives the uniqueness in (c).

For existence, let $D$ be a $(d+1)$-simplex with $\abs{K}$ in its interior. Every
simplex of $K$, and $D$, is an intersection of finitely many closed half-spaces. The
hyperplanes that bound these half-spaces cut $D$ into convex polytopes, and every
simplex of $K$ is a union of faces of these polytopes. So a barycentric subdivision of
this polytopal complex is a triangulation $T$ of $D$ that contains a subdivision of $K$
as a subcomplex. Orient the $(d+1)$-simplices of $T$ by $\real^{d+1}$ and every
$d$-simplex $s$ of $T$ that lies in a $d$-simplex $e$ of $K$ like $e$, and let
$\operatorname{Sd}z$ be the subdivision of $z$, the $d$-chain of $T$ with value $z(e)$
on such $s$ and $0$ on the other $d$-simplices; it is a cycle, because subdivision
commutes with the boundary. As $H_d(D)=0$, there is a
$(d+1)$-chain $\theta$ of $T$ with $\bd\theta=\operatorname{Sd}z$. Thus across a
$d$-simplex $s$ of $T$ in the interior of $D$ the values of $\theta$ on the two sides
differ by $z(e)$, head side minus tail side, if $s$ lies in some $e\in K_d$, and they
agree otherwise; and $\theta$ vanishes on every $(d+1)$-simplex with a $d$-face in
$\bd D$. The set $\real^{d+1}\setminus\operatorname{int}D$ is connected and misses
$\abs{K}$, so it lies in $\nu_0$, and the bounded voids lie in $D$. Let $O$ be the interior of a $(d+1)$-simplex of $K$, a bounded void, or
$\nu_0\cap D$. Then $O$ is connected (for $\nu_0\cap D$, it is the image of $\nu_0$
under the radial retraction of $\real^{d+1}$ onto $D$) and open in $D$, so it stays
connected when the $(d-1)$-skeleton of $T$ is removed. Hence any two $(d+1)$-simplices
of $T$ in $O$ are joined by a sequence of such simplices in which consecutive ones
share a $d$-face that is not contained in a $d$-simplex of $K$, and $\theta$ is constant
on $O$. These constants define a function $w$ on $\Cells$ with $w(\nu_0)=0$ and
$\bbd w=z$. Moreover, for a cell $\sigma\ne\nu_0$ with indicator function $\ind{\sigma}$,
by the same argument the subdivision of $\bbd\ind{\sigma}$ is the boundary of the sum of the $(d+1)$-simplices
of $T$ in $\sigma$, so $\bbd\ind{\sigma}$ is a cycle, and
$\bbd\ind{\nu_0}=-\sum_{\sigma\ne\nu_0}\bbd\ind{\sigma}$.

So $\bbd w$ is a cycle for every $w$, every cycle $z$ is $\bbd w_z$, and
$z=\sum_{\sigma\ne\nu_0}w_z(\sigma)\,\bbd\ind{\sigma}$; these cycles are linearly
independent because $\bbd w=0$ only for constant $w$.

(d) We have $z-z'=\bd\pi$ with $\pi\in C_{d+1}(K)$ if and only if $w_z-w_{z'}=\pi$ on
$K_{d+1}$ and $w_z-w_{z'}=0$ on $\cV$, by uniqueness. Thus
$z\mapsto w_z|_{\cV\setminus\{\nu_0\}}$ induces an injective homomorphism
$H_d(K)\to\integer^\beta$; it is onto because $w_{\bbd\ind{\nu}}=\ind{\nu}$ for
$\nu\ne\nu_0$. Finally $\sum_{\nu\in\cV}\bbd\ind{\nu}=-\bd\bigl(\sum_\tau\tau\bigr)$ is
a boundary, so the classes of any $\beta$ of the $\beta+1$ cycles $\bbd\ind{\nu}$
generate $H_d(K)$ and form a basis.
\end{proof}

The function $w_z$ is the winding number of $z$: its value on a cell is the
intersection number of $z$ with a generic path from infinity to that cell, and its
values on the voids are the coordinates of the homology class of $z$ under Alexander
duality. The next lemma records its elementary properties.

\begin{lemma}[Winding number; folklore]\label{lem:winding}
Let $z$ be a $d$-cycle and $w_z$ the function of Proposition~\ref{prop:voids}(c).
\begin{enumerate}
\item[\textup{(a)}] For every walk in $\bar G(K)$ from $\nu_0$ to a cell $\sigma$, the
sum of $z(e)$ over the arcs $e^*$ traversed along their direction, minus the sum over
the arcs traversed against it, is $w_z(\sigma)$. Given $\bar G(K)$, the function $w_z$
is computed in $O(m+n)$ time by a traversal.
\item[\textup{(b)}] $z$ is homologous to $\sum_{\nu\ne\nu_0}w_z(\nu)\,\bbd\ind{\nu}$.
\item[\textup{(c)}] If a $d$-cochain $p$ has net inflow $1$ at a cell $\sigma'$, $-1$ at
a cell $\sigma$ and $0$ at all other cells, then $p(z)=w_z(\sigma')-w_z(\sigma)$.
\item[\textup{(d)}] For a $d$-chain $z$ that is not a cycle there is no function $w$
with $\bbd w=z$.
\end{enumerate}
\end{lemma}

\begin{proof}
(a) $w_z(\bhd(e))=w_z(\btl(e))+z(e)$ for every $e$, and $\bar G(K)$ is connected.
(b) Let $\pi$ be the chain that equals $w_z$ on $K_{d+1}$ and $0$ on $\cV$. Then
$z-\sum_{\nu\ne\nu_0}w_z(\nu)\,\bbd\ind{\nu}=\bbd\pi=\bd\pi$. (c)
$p(z)=p(\bbd w_z)=\sum_{\rho\in\Cells}w_z(\rho)\,p(\bbd\ind{\rho})$. (d) is
Proposition~\ref{prop:voids}(b).
\end{proof}

In \cite{Lyman2024} the function $w_z$ is computed as a shortest-path distance in
$\bar G(K)$ with arc lengths $\pm z(e)$; as noted there, all walks between two cells
have the same length, which is (a), so a traversal suffices. By (d) the description is
limited to cycles.

\begin{lemma}[Zero coboundary on cells]\label{lem:coboundary}
Let $p$ be an integral $d$-cochain with net inflow $p(\bbd\ind{\sigma})=0$ at every cell
$\sigma$. Then $p$ is a coboundary of $K$.
\end{lemma}

\begin{proof}
By Proposition~\ref{prop:voids}(c), $p$ vanishes on $Z_d(K)$, so $p=g\circ\bd_d$ for a
homomorphism $g\colon B_{d-1}(K)\to\integer$, and $p$ is a coboundary of $K$ if $g$
extends to $C_{d-1}(K)$. The group $C_{d-1}(K)/B_{d-1}(K)$ contains $H_{d-1}(K)$ with
quotient $C_{d-1}(K)/Z_{d-1}(K)\cong B_{d-2}(K)$, which is free; so it is isomorphic to
$H_{d-1}(K)\oplus B_{d-2}(K)$. If $H_{d-1}(K)$ has no torsion, this group is free,
$B_{d-1}(K)$ is a direct summand of $C_{d-1}(K)$, and $g$ extends. Now
$H^d(K)\cong\tilde H_0(S^{d+1}\setminus\abs{K})$ is free by Alexander duality
\cite[Cor.~3.45]{Hatcher2002online}, and by the universal coefficient theorem its torsion
subgroup is isomorphic to that of $H_{d-1}(K)$.
\end{proof}

Besides Proposition~\ref{prop:voids}(c), the embedding enters this proof only through
the torsion-freeness of $H_{d-1}(K)$; for a real-valued $\rho$ the lemma needs no
duality.

\begin{lemma}[The cost is paid at the voids]\label{lem:cost}
Let $z$ be a $d$-cycle, $w=w_z$, and let $(f,g)$ be a circulation of $G^\alpha(K)$. For
a void $\nu$ let $\operatorname{in}_f(\nu)=\sum_{e:\,\bhd(e)=\nu}f(e)-\sum_{e:\,\btl(e)=\nu}f(e)$
be the net inflow of $f$ at $\nu$ in $\bar G(K)$. Then
\[
  f(z)=\sum_{\nu\in\cV}w(\nu)\operatorname{in}_f(\nu)-\sum_{\tau\in K_{d+1}}w(\tau)\,g(\tau).
\]
\end{lemma}

\begin{proof}
$f(z)=f(\bbd w)=\sum_e f(e)\bigl(w(\bhd(e))-w(\btl(e))\bigr)$ is the sum over all cells
$\sigma$ of $w(\sigma)$ times the net inflow of $f$ at $\sigma$, and the net inflow at
$\tau\in K_{d+1}$ is $(\cobd f)(\tau)=-g(\tau)$.
\end{proof}

So for a cycle the network can be read without the costs on the arcs $e^*$. For OHCP
a circulation of $G(K)$ is a flow in $\bar G(K)$ that is conserved at the
$(d+1)$-simplices, and a unit of it that runs from a void $\nu$ to a void $\nu'$ costs
$w(\nu')-w(\nu)$: the voids of large winding number act as sources and those of small
winding number as sinks, without any supplies being prescribed. For SFN a unit that
enters $\tau$ through its area arc costs $-w(\tau)$. This is the reading of voids as
sources and sinks in \cite{Lyman2024}; Section~\ref{sec:earlier} compares the two
networks. The optimality conditions of Proposition~\ref{thm:optimality} take the same form.

\begin{theorem}[Optimality on embedded complexes]\label{thm:optimality-embedded}
Let $\alpha=0$, let $z$ be a $d$-cycle with $w=w_z$, and let $f$ be a feasible integral
circulation of $G(K)$. Regard the residual arcs of $f$ as arcs of $\bar G(K)$, and for a
residual cycle $C$ let $p_C$ be the $d$-cochain that counts the arcs of $C$, with $+1$
for an arc along $e^*$ and $-1$ for an arc against it.
\begin{enumerate}
\item[\textup{(a)}] A path of residual arcs in $\bar G(K)$ from a cell $\sigma$ to a
cell $\sigma'$ has cost $w(\sigma')-w(\sigma)$.
\item[\textup{(b)}] $f$ is optimal if and only if no path of residual arcs in
$\bar G(K)$ leads from a void $\nu$ to a void $\nu'$ with $w(\nu')<w(\nu)$.
\item[\textup{(c)}] A simple residual cycle $C$ of $G(K)$ is, in $\bar G(K)$, a cycle
through $(d+1)$-simplices or a path from a void to a void through $(d+1)$-simplices.
In the first case, and in the second if the two voids coincide, $C$ has cost $0$ and
$p_C$ is a coboundary of $K$.
\item[\textup{(d)}] Let $f$ be optimal. Then $f$ is the only optimal circulation if and
only if there is no simple residual cycle $C$ of cost $0$ with $p_C\ne0$. By
\textup{(c)}, for such a cycle $p_C$ is a coboundary of $K$, or $C$ is a path between
two distinct voids of equal winding number.
\end{enumerate}
\end{theorem}

\begin{proof}
(a) A residual arc of $e^*$ runs from $\btl(e)$ to $\bhd(e)$ with cost
$z(e)=w(\bhd(e))-w(\btl(e))$, or in the opposite direction with cost $-z(e)$; the costs
telescope along a path.

(c) An arc of $G(K)$ touches $\onode$ exactly if the corresponding side of its
$d$-simplex is a void. So a simple cycle that avoids $\onode$ is a cycle of $\bar G(K)$
through $(d+1)$-simplices, and a simple cycle through $\onode$ leaves $\onode$ once and
returns once: in $\bar G(K)$ it is a path from a void $\nu$ to a void $\nu'$ whose inner
nodes are $(d+1)$-simplices (a loop at $\onode$ is the case of a single arc between two
voids). If $C$ is closed in $\bar G(K)$, its cost is $0$ by (a), and $p_C$ has net
inflow $0$ at every cell, so it is a coboundary of $K$ by Lemma~\ref{lem:coboundary}.

(b) By Proposition~\ref{thm:optimality}, $f$ is optimal if and only if there is no negative
residual cycle, and a negative residual cycle contains a negative simple one. By (a)
and (c), a simple residual cycle is negative if and only if it is a residual path from a
void $\nu$ to a void $\nu'$ with $w(\nu')<w(\nu)$. Conversely, a residual path in
$\bar G(K)$ from $\nu$ to $\nu'$ with $w(\nu')<w(\nu)$ is, in $G(K)$, a closed residual
walk of negative cost.

(d) If $C$ is a simple residual cycle of cost $0$ with $p_C\ne0$, then $f+p_C$ is a
feasible circulation of the same cost, different from $f$. Conversely, let $f'\ne f$ be
optimal. For every $e$ with $f'(e)>f(e)$ the arc from $\tl(e)$ to $\hd(e)$ is residual,
and for every $e$ with $f'(e)<f(e)$ the opposite arc is; with the amounts
$\abs{f'(e)-f(e)}$ on these arcs, $f'-f$ is a non-negative circulation in the residual
network, hence a positive combination of simple residual cycles \cite[Property~3.6]{AhMaOr1993ph}, none
of which uses both arcs of a $d$-simplex. Their costs are non-negative by
Proposition~\ref{thm:optimality} and add up, with positive coefficients, to
$f'(z)-f(z)=0$. So each of them has cost $0$, and each has $p_C\ne0$.
\end{proof}

\begin{remark}[Orientation conventions]\label{rem:orientation}
The orientation of the $(d+1)$-simplices by the ambient space is one orientation in the
sense of Section~\ref{sec:prelim}; any other one differs from it by a sign on each
class of $(d+1)$-simplices that are joined by sequences of simplices sharing $d$-faces.
The $d$-simplices may be oriented arbitrarily: reversing $e$ changes the signs of
$z(e)$, $x(e)$ and $f(e)$ together. In the figures of this paper for $d=1$ the
positively oriented triangles are clockwise, as in \cite{Lyman2024}; then $w_z$ is
positive inside a clockwise cycle.
\end{remark}

\section{Total variation and minimum cuts}\label{sec:tv}

In terms of potentials, the shift by the winding number reads $\varphi=w-\pi$, and it
turns \eqref{eq:msfn} into a problem about functions on the cells. For $\varphi\colon\Cells\to\integer$ and $U\subseteq\Cells$ let
\[
  \TV_c(\varphi)=\norm{\bbd\varphi}_c=\sum_{e\in K_d}c_e\,\abs{\varphi(\bhd(e))-\varphi(\btl(e))},
  \qquad
  \cut_c(U)=\TV_c(\ind{U}),
\]
where $\ind{U}$ is the indicator function of $U$, so that $\cut_c(U)$ is the total weight
of the $d$-simplices with exactly one side in $U$, and write $\alpha(U)=\sum_{\tau\in U\cap K_{d+1}}\alpha_\tau$. The following is the
simplicial counterpart of \cite[Thms~2.1 and 2.3]{MoVi2007aaa} (compare Sullivan's
description of the continuous dual as total-variation minimization of a circle-valued
potential \cite[p.~28]{Su1990thesis}); its proof is a change of variables.

\begin{proposition}[SFN is $L^1$TV of the winding number]\label{prop:tv}
Let $z$ be a $d$-cycle and $w=w_z$. Then
\[
  \FNa(z)=\min\Bigl\{\TV_c(\varphi)+\sum_{\tau\in K_{d+1}}\alpha_\tau\abs{\varphi(\tau)-w(\tau)}
  \;:\;\varphi\colon\Cells\to\integer,\ \varphi|_{\cV}=w|_{\cV}\Bigr\}.
\]
The decompositions $(x,\pi)$ of $z$ correspond bijectively to the feasible $\varphi$
via $\varphi=w-\pi$ on $K_{d+1}$, and then $x=\bbd\varphi$ and $\varphi=w_x$.
\end{proposition}

\begin{proof}
Extend $\pi\in C_{d+1}(K)$ by zero to $\cV$ and put $\varphi=w-\pi$. Then
$\varphi|_{\cV}=w|_{\cV}$ and $x=z-\bd\pi=\bbd w-\bbd\pi=\bbd\varphi$, so
$\norm{x}_c=\TV_c(\varphi)$ and
$\norm{\pi}_\alpha=\sum_\tau\alpha_\tau\abs{\varphi(\tau)-w(\tau)}$. Every feasible
$\varphi$ arises in this way, and $\varphi=w_x$ by Lemma~\ref{lem:winding}.
\end{proof}

For OHCP the fidelity term is absent, and the problem is to minimize the total
variation of a function on the cells with prescribed values on the voids. For
$k\in\integer$ let $W_k=\{\sigma\in\Cells : w(\sigma)\ge k\}$ be the superlevel sets of
$w$, and consider the \emph{level problem}
\begin{equation}\label{eq:level}
  \mu_k=\min\bigl\{E_k(U) : U\subseteq\Cells,\ U\cap\cV=W_k\cap\cV\bigr\},
  \qquad E_k(U)=\cut_c(U)+\alpha(U\symdiff W_k).
\end{equation}
It is a minimum $s$--$t$ cut problem: take $\bar G(K)$ with capacity $c_e$ on $e^*$ in
both directions, join $s$ to the voids in $W_k$ and the remaining voids to $t$ by arcs
of infinite capacity, and join $s$ to $\tau$ if $\tau\in W_k$, and $\tau$ to $t$
otherwise, by an arc of capacity $\alpha_\tau$. The cuts of finite capacity are the sets
$\{s\}\cup U$ with $U$ feasible for \eqref{eq:level}, and their capacity is $E_k(U)$.
The next theorem is the threshold theorem for total variation with convex fidelity
\cite[Thm~3.1]{Hochbaum2001jacm}, \cite[Prop.~1, Lemma~1, Prop.~2]{DaSi2006jmiv}, applied to
the problem of Proposition~\ref{prop:tv} with the voids as nodes of fixed value; we
include the short proof for completeness. Its continuum analogue is
\cite[Prop.~2]{ChEs2005siap}.

\begin{theorem}[Minimum-cut decomposition]\label{thm:cuts}
Let $z$ be a $d$-cycle, $w=w_z$, and let $k_0$ and $k_1$ be the minimum and the maximum
of $w$ on $\Cells$.
\begin{enumerate}
\item[\textup{(a)}] $\displaystyle\FNa(z)=\sum_{k=k_0+1}^{k_1}\mu_k=\sum_{k=k_0+1}^{k_1}\FNa\bigl(\bbd\ind{W_k}\bigr)$.
\item[\textup{(b)}] For any optimal solutions $U_k$ of the level problems,
$k=k_0+1,\dots,k_1$,
\[
  x^\star=\sum_{k}\bbd\ind{U_k},
  \qquad
  \pi^\star=\sum_{k}\bigl(\ind{W_k}-\ind{U_k}\bigr)\Big|_{K_{d+1}}
\]
is an optimal decomposition of $z$, with $\norm{x^\star}_c=\sum_k\cut_c(U_k)$ and
$\norm{\pi^\star}_\alpha=\sum_k\alpha(U_k\symdiff W_k)$. The $U_k$ can be chosen nested,
$U_{k_0+1}\supseteq\dots\supseteq U_{k_1}$, and then they are the superlevel sets of
$w_{x^\star}$.
\end{enumerate}
\end{theorem}

\begin{proof}
For integers $p,q\in[k_0,k_1]$ we have
$\abs{p-q}=\sum_{k=k_0+1}^{k_1}\abs{[p\ge k]-[q\ge k]}$, where $[P]$ is $1$ if $P$
holds and $0$ otherwise. Let $\varphi$ be feasible for Proposition~\ref{prop:tv}.
Replacing $\varphi$ by $\min\{\max\{\varphi,k_0\},k_1\}$ preserves feasibility and
increases neither term of the objective, so we may assume $k_0\le\varphi\le k_1$.
Applying the identity to every term, the objective value of $\varphi$ equals
$\sum_k E_k(\{\varphi\ge k\})$, and $\varphi|_{\cV}=w|_{\cV}$ says that
$\{\varphi\ge k\}$ is feasible for \eqref{eq:level}. Hence $\FNa(z)\ge\sum_k\mu_k$.
Conversely, let $U_k$ be optimal for level $k$ and put
$\varphi^\star=k_0+\sum_k\ind{U_k}$. For a void $\nu$ we get
$\varphi^\star(\nu)=k_0+\abs{\{k : k_0<k\le w(\nu)\}}=w(\nu)$, so $\varphi^\star$ is
feasible. As $w=k_0+\sum_k\ind{W_k}$, the triangle inequality bounds its objective
value by $\sum_k E_k(U_k)=\sum_k\mu_k$. This proves the first equality of (a), and
equality holds in every use of the triangle inequality, which gives (b) with
$x^\star=\bbd\varphi^\star$ and $\pi^\star=w-\varphi^\star$ by
Proposition~\ref{prop:tv}. That the optimal sets can be chosen nested follows from the
submodularity of $\cut_c$, as in \cite{Hochbaum2001jacm,DaSi2006jmiv}
(Lemma~\ref{lem:nested}); for a nested family $\{\varphi^\star\ge k\}=U_k$. For the
second equality of (a), $z_k=\bbd\ind{W_k}$ is a cycle by Proposition~\ref{prop:voids}(b), and
its winding number is $\ind{W_k}$ or $\ind{W_k}-1$. It takes two consecutive values, so
by the first equality $\FNa(z_k)$ is the value of a single level problem of $z_k$, which
coincides with the level problem $k$ of $z$.
\end{proof}

\begin{lemma}[Nested level sets]\label{lem:nested}
Let $k\le k'$, let $U$ be feasible for the level problem $k$ and $U'$ for the level
problem $k'$. Then $U\cup U'$ is feasible for level $k$, $U\cap U'$ is feasible for
level $k'$, and
\begin{equation}\label{eq:submod}
  E_k(U\cup U')+E_{k'}(U\cap U')\le E_k(U)+E_{k'}(U').
\end{equation}
Consequently the optimal solutions of a level problem are closed under union and
intersection, and the largest optimal solutions $U_k$ of all levels form a nested
family, $U_k\supseteq U_{k'}$ for $k\le k'$; so do the smallest ones.
\end{lemma}

\begin{proof}
Feasibility holds because $W_{k'}\subseteq W_k$. The function $\cut_c$ is submodular. A
$(d+1)$-simplex $\tau$ contributes equally to the fidelity terms on both sides of
\eqref{eq:submod} unless $\tau\in U'\setminus U$, in which case it contributes
$\alpha_\tau([\tau\notin W_k]+[\tau\in W_{k'}])$ on the left and
$\alpha_\tau([\tau\in W_k]+[\tau\notin W_{k'}])$ on the right, and the first quantity
is at most the second because $W_{k'}\subseteq W_k$. If $U$ and $U'$ are optimal, the
right side of \eqref{eq:submod} is $\mu_k+\mu_{k'}$, so $U\cup U'$ and $U\cap U'$ are
optimal for their levels. With $k=k'$ this is the closure under union and
intersection, so there is a largest optimal solution $U_k$; and for $k<k'$ the set
$U_k\cup U_{k'}$ is optimal for level $k$, hence contained in $U_k$. The smallest
optimal solutions are treated in the same way.
\end{proof}

\begin{remark}[Other values on the voids]\label{rem:omega}
The proof of Theorem~\ref{thm:cuts} uses the values of $w$ on the voids only as a
constraint. For any $\omega\colon\cV\to\integer$ let $M(\omega)$ be the minimum of the
objective of Proposition~\ref{prop:tv} over the functions $\varphi$ with
$\varphi|_{\cV}=\omega$, and let
$\mu_k(\omega)=\min\{E_k(U):U\subseteq\Cells,\ U\cap\cV=\{\nu:\omega(\nu)\ge k\}\}$,
with $E_k$ defined by the superlevel sets $W_k$ of $w$ as before. The same proof gives
$M(\omega)=\sum_k\mu_k(\omega)$, where $\mu_k(\omega)=0$ unless $k$ lies above the
minimum and not above the maximum of the values of $\omega$ on $\cV$ and of $w$ on
$K_{d+1}$; Lemma~\ref{lem:nested} holds for these level problems as well. For
$\omega=w|_{\cV}$ this is Theorem~\ref{thm:cuts}(a). We use the general form in
Section~\ref{sec:earlier}.
\end{remark}

\begin{corollary}[OHCP as nested cuts]\label{cor:ohcp}
Let $z$ be a $d$-cycle, let $\zeta_1<\zeta_2<\dots<\zeta_r$ be the distinct values of
$w_z$ on the voids, so that $r\le\beta_d+1$, and let $\kappa_i$ be the minimum of $\cut_c(U)$ over all
$U\subseteq\Cells$ with $U\cap\cV=\{\nu : w_z(\nu)\ge\zeta_{i+1}\}$. Then
\[
  \FN_0(z)=\min\bigl\{\norm{x}_c : x \text{ homologous to } z\bigr\}
  =\sum_{i=1}^{r-1}(\zeta_{i+1}-\zeta_i)\,\kappa_i ,
\]
and for any minimizers $U_1,\dots,U_{r-1}$ the cycle
$x^\star=\sum_i(\zeta_{i+1}-\zeta_i)\,\bbd\ind{U_i}$ is an optimal cycle homologous to
$z$. The minimizers can be chosen nested, $U_1\supseteq\dots\supseteq U_{r-1}$, and then
the winding number of $x^\star$ takes only the values $\zeta_1,\dots,\zeta_r$. So an
optimal homologous cycle is the sum, with multiplicities $\zeta_{i+1}-\zeta_i$, of at
most $\beta_d$ nested minimum cuts.
\end{corollary}

\begin{proof}
For $\alpha=0$ the level problem \eqref{eq:level} depends on $k$ only through
$W_k\cap\cV$. It has value $0$ if $W_k\cap\cV$ is empty or all of $\cV$, and it is the
same problem for all $k$ with $\zeta_i<k\le\zeta_{i+1}$. Apply
Theorem~\ref{thm:cuts}(b) to the family that consists of all cells for $k\le\zeta_1$,
of $U_i$ for $\zeta_i<k\le\zeta_{i+1}$, and of the empty set for $k>\zeta_r$. Nested
minimizers exist by Theorem~\ref{thm:cuts}(b), since the level problem $\zeta_{i+1}$ is
the problem that defines $\kappa_i$. If the $U_i$ are nested, then so is this family, and its members are the superlevel sets of
$w_{x^\star}$.
\end{proof}

\begin{figure}[t]
  \centering
  \includegraphics[width=\textwidth]{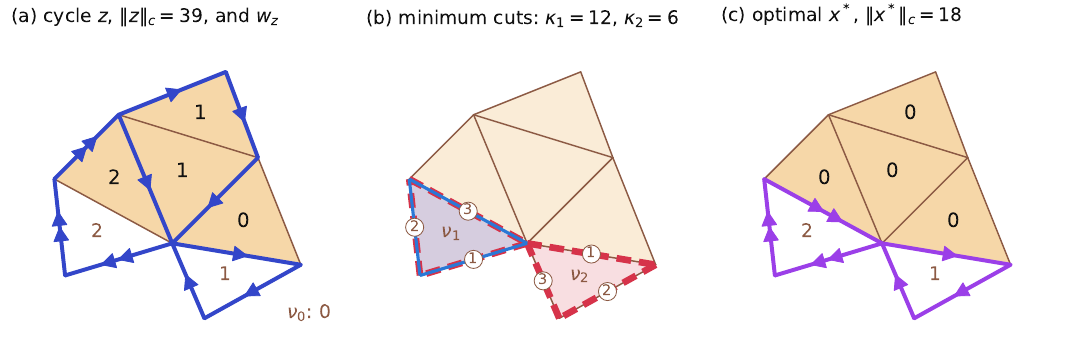}
  \caption{Corollary~\ref{cor:ohcp} on the complex of Figure~\ref{fig:example}. (a) A
  cycle $z$ with winding numbers $(0,2,1)$ around $\nu_0$, $\nu_1$, $\nu_2$. (b) The
  minimum cuts of the two levels, with the weights of their edges: $U_1$ (dashed)
  separates $\nu_1$ and $\nu_2$ from $\nu_0$, and $U_2\subseteq U_1$ (solid) separates
  $\nu_1$ from $\nu_0$ and $\nu_2$. (c) The optimal homologous cycle
  $x^\star=\bbd\ind{U_1}+\bbd\ind{U_2}$, of weight $\kappa_1+\kappa_2=18$, and its
  winding numbers. The superlevel sets of $w_z$ are cuts of capacities $27$ and $12$.}
  \label{fig:cuts}
\end{figure}

Figure~\ref{fig:cuts} shows an example with two nested cuts.

\begin{corollary}[Two-valued winding numbers]\label{cor:single}
Let $z$ be a $d$-cycle whose winding number takes exactly two values $k_0<k_1$ on
$\Cells$, and let $W=\{\sigma:w_z(\sigma)=k_1\}$. Then $\FNa(z)=(k_1-k_0)\,\mu$, where
$\mu=\min\{\cut_c(U)+\alpha(U\symdiff W):U\cap\cV=W\cap\cV\}$ is the value of a single
minimum $s$--$t$ cut, and for every minimizer $U$ the pair
$x^\star=(k_1-k_0)\,\bbd\ind{U}$,
$\pi^\star=(k_1-k_0)(\ind{W}-\ind{U})|_{K_{d+1}}$ is an optimal decomposition of $z$.
This applies with $k_1-k_0=1$ if $z$ is the fundamental cycle of a connected closed
orientable $d$-manifold that is embedded in $\real^{d+1}$ as a subcomplex of $K$.
\end{corollary}

\begin{proof}
All level problems with $k_0<k\le k_1$ coincide, since $W_k=W$ for these $k$; apply
Theorem~\ref{thm:cuts}(b) with $U_k=U$. In the last statement, the complement of the
manifold has two components by Alexander duality \cite[Cor.~3.45]{Hatcher2002online}. Two
cells in the same component are joined by a walk in $\bar G(K)$ that uses no
$d$-simplex of the manifold, and $z$ vanishes on the other $d$-simplices; so $w_z$ is
constant on the cells of each component, and the two values differ by one.
\end{proof}

For boundaries of shapes on pixel grids this single cut is the graph cut of
\cite[\S3]{Vietal2010}; cf.\ \cite{GrPoSe1989}.

\begin{remark}[Computing the cuts]\label{rem:msfn-levels}
Given $\bar G(K)$ (computing the voids from coordinates is a separate step), the sets
$U_i$ of Corollary~\ref{cor:ohcp} are obtained by one parametric maximum-flow
computation \cite{GaGrTa1989}, \cite[\S4]{Hochbaum2001jacm}, or by divide and conquer over
the levels (solve the median level, contract its two sides, recurse; this is correct
by Lemma~\ref{lem:nested}) in $O(1+\log\beta_d)$ rounds of maximum-flow computations,
each round on graphs of total size $O(m+n)$ \cite[\S4.2.1]{Hochbaum2001jacm},
\cite[\S4.2]{DaSi2006jmiv}. The number of these computations does not depend on the size of
the coefficients of $z$. The same holds for SFN on embedded complexes: there are at
most $n+\beta_d$ distinct level problems, one for each value of $w_z$ above its
minimum.
\end{remark}

\section{Puncturing and the hat complex}\label{sec:puncture}

The area arcs have a topological reading, in which SFN becomes OHCP on a slightly
larger complex. Let $K$ be an orientable weak $(d+1)$-pseudomanifold with weights $c$
and $\alpha$. The \emph{punctured complex} $\Kpunct$ has the $d$- and
$(d+1)$-simplices of $K$ and one additional $d$-cell $u_\tau$ of weight $\alpha_\tau$
for every $\tau\in K_{d+1}$, with boundary map $\bd^\circ\tau=\bd\tau-u_\tau$. It is a
chain complex in the degrees $d+1$ and $d$, not a simplicial complex. Geometrically,
$u_\tau$ is the boundary sphere of a small open ball removed from the interior of
$\tau$.

\begin{proposition}[Puncturing]\label{prop:puncture}
The chains of $\Kpunct$ homologous to $z\in C_d(K)$ are exactly the chains
$x^\circ=(z-\bd\pi)+\sum_\tau\pi(\tau)\,u_\tau$ with $\pi\in C_{d+1}(K)$, and the
weight of $x^\circ$ is $\norm{z-\bd\pi}_c+\norm{\pi}_\alpha$. Hence SFN on $K$ is OHCP
on $\Kpunct$. The cell $u_\tau$ has the single coface $\tau$, and its arc in
$G(\Kpunct)$ runs from $\tau$ to $\onode$; so $G(\Kpunct)$ is $G^\alpha(K)$ with the
area arcs reversed.
\end{proposition}

\begin{proof}
$\bd^\circ\pi=\bd\pi-\sum_\tau\pi(\tau)\,u_\tau$ for $\pi\in C_{d+1}(K)$. As
$(\bd^\circ\tau)(u_\tau)=-1$, the coface $\tau$ is the tail of the arc of $u_\tau$, and
the missing coface, replaced by $\onode$, is its head.
\end{proof}

For embedded $K$ and a cycle $z$ the punctures are additional voids with winding
number $w_z(\tau)$: the fidelity term of Proposition~\ref{prop:tv} becomes a prescribed
value on them, and Theorem~\ref{thm:cuts} for $K$ is, at the level of chains, its case
$\alpha=0$ for $\Kpunct$. The arcs of the cells $u_\tau$ are the terminal edges by
which graph-cut methods encode unary terms \cite{BoJo2001,KoZa2004}, realized here as
boundary spheres, much as cells attached to a complex realize the terminals of
boundary-value problems \cite{KiGo2004tr,MaNa2021}; the area arc itself is the standard
reduction recalled after the proof of Theorem~\ref{thm:reduction}.

\begin{remark}[The hat complex]\label{rem:hat}
The hat complex of \cite{Lyman2024} adds to $K$, for every $(d+1)$-simplex $\tau$, a
$d$-cell $u_\tau$ of weight $\alpha_\tau$ and a $(d+1)$-cell $\hat\tau$, with
$\hat\bd\tau=\bd\tau+u_\tau$ and $\hat\bd\hat\tau=-u_\tau$, and it treats SFN on $K$ as
OHCP on this complex for the $(d+1)$-chains that vanish on the cells $\hat\tau$. This
restriction is part of the definition: without it the cells $\hat\tau$ cancel the cells
$u_\tau$, and the problem is OHCP on $K$. The hat complex is the punctured complex with
the punctures refilled by the cells $\hat\tau$, on which $\pi=0$, and with $u_\tau$
oriented the other way; identifying all cells $\hat\tau$ with $\onode$ turns the arc of
$u_\tau$ into the area arc. Like $\Kpunct$ it is a chain complex, not a simplicial
complex.
\end{remark}

\section{The earlier network: sources and sinks at the voids}\label{sec:earlier}

In this section $K$ is embedded in $\real^{d+1}$ as in Section~\ref{sec:embedded}. The
network of \cite{Lyman2024} is built on $\bar G(K)$ and keeps the voids as separate
nodes. In the present notation it is the following. Its nodes are the cells and two
further nodes $s$ and $t$. Every $d$-simplex $e$ gives two arcs of capacity $c_e$, one
from $\btl(e)$ to $\bhd(e)$ of cost $z(e)$ and one back of cost $-z(e)$. There is an
arc from $t$ to $s$, and the voids are attached to $s$ and $t$ by arcs $s\to\nu$ and
$\nu\to t$; all these arcs have cost $0$ and no capacity bound. For SFN there are two
more nodes $s'$ and $t'$ with arcs $s\to s'$ and $t'\to t$ of cost $0$ and no capacity
bound, and for every $(d+1)$-simplex $\tau$ arcs $s'\to\tau$ and $\tau\to t'$ of cost
$0$ and capacity $\alpha_\tau$.

Which voids are attached to $s$ and which to $t$ is decided, for a $d$-cycle $z$, by
the sign of the winding number $w=w_z$. In the \emph{sign-based network} the voids
with $w>0$ are \emph{sources}, attached to $s$ only; the voids with $w<0$ are
\emph{sinks}, attached to $t$ only; and the voids with $w=0$ are \emph{transit} voids,
attached to both. If no void has a negative winding number, the voids with $w=0$ are
sinks instead; if none has a positive one, they are sources; and if $w=0$ on all
voids, all of them are transit voids. We write $S$, $T$ and $Q$ for the sets of
sources, sinks and transit voids. In the \emph{transit network} every void is attached
to both $s$ and $t$; it is defined for every integral $d$-chain $z$.

\begin{theorem}[Every void transit]\label{thm:transit}
Let $z$ be an integral $d$-chain.
\begin{enumerate}
\item[\textup{(a)}] Identifying the nodes $\cV\cup\{s,t,s',t'\}$ of the transit network
and deleting the arcs without capacity bound gives $G^\alpha(K)$ in its form with
non-negative flows. The feasible circulations of the transit network restrict onto
those of $G^\alpha(K)$, with the same costs; so its minimum cost is $-\FNa(z)$.
\item[\textup{(b)}] Let $p$ be integral potentials on the nodes of the transit network under
which no residual arc of a minimum-cost circulation has negative reduced cost. Then $p$
is constant on $\cV\cup\{s,t\}$, and if this constant is $0$, then $\pi=p|_{K_{d+1}}$
and $x=z-\bd\pi$ form an optimal decomposition of $z$.
\end{enumerate}
In particular, nothing depends on the signs or on the values of the winding numbers.
\end{theorem}

\begin{proof}
(a) The nodes of $\cV\cup\{s,t\}$ are joined by the uncapacitated arcs
$\nu\to t\to s\to\nu'$ into a strongly connected graph. Conservation at the identified
node is the sum of the conservation equations at these nodes, in which the deleted
arcs cancel; so a feasible circulation of the transit network restricts to a feasible
circulation of the contracted network, of the same cost. Conversely, a feasible
circulation of the contracted network leaves imbalances at the nodes of
$\cV\cup\{s,t\}$ that add up to zero, and these are repaired by flows along the
uncapacitated arcs, which cost nothing. The node $s'$ has the single entering arc
$s\to s'$ and the node $t'$ the single leaving arc $t'\to t$; the flows on these arcs
are determined by conservation, so $s'$ and $t'$ are identified with $s$ and $t$ in the
same way. The two arcs of $e$ become the two arcs of $e^*$, since a void end becomes
$\onode$, and the arcs $s'\to\tau$, $\tau\to t'$ become the two arcs of the area arc.
The value follows from Theorem~\ref{thm:reduction}.

(b) The uncapacitated arcs are residual in their own direction, so
$p(s)\ge p(\nu)\ge p(t)\ge p(s)$ for every void $\nu$, and $p(s')\le p(s)$,
$p(t')\ge p(t)$. Let the constant be $0$, and let $(f,g)$ be the minimum-cost
circulation of $G^\alpha(K)$ obtained in (a). The arcs of $e$ have the reduced costs
$x(e)$ and $-x(e)$, which gives the first two implications of
Theorem~\ref{thm:reduction}(b) as in the proof of Theorem~\ref{thm:reduction}(c). Let
$\pi(\tau)>0$. The arc $s'\to\tau$ has reduced cost $p(s')-\pi(\tau)<0$, so it is not
residual: it is saturated. If the arc $\tau\to t'$ carried flow, its reverse would be
residual, so $p(t')\ge\pi(\tau)>0$; but then $t'\to t$ carries flow, its reverse is
residual, and $p(t')\le p(t)=0$, a contradiction. So $g(\tau)=\alpha_\tau$, that is,
$(\cobd f)(\tau)=-\alpha_\tau$. The case $\pi(\tau)<0$ is symmetric, and $(x,\pi)$ is
optimal by Theorem~\ref{thm:reduction}(b).
\end{proof}

So $G^\alpha(K)$ is the transit network with the device $s$, $t$, $s'$, $t'$ and the
voids collapsed to the one node $\onode$, and the equalities $\pi(\nu)=0$ at the voids
are consequences of attaching every void in both directions. With arcs in one
direction only, they become inequalities:

\begin{theorem}[The sign-based network]\label{thm:sign}
Let $z$ be a $d$-cycle, $w=w_z$, let $A_\alpha(z)$ be minus the minimum cost of a
circulation of the sign-based network, and let $a^+=\max_{\cV}w$ and
$a^-=\min_{\cV}w$.
\begin{enumerate}
\item[\textup{(a)}] $A_\alpha(z)$ is the minimum of the objective of
Proposition~\ref{prop:tv},
$\TV_c(\varphi)+\sum_\tau\alpha_\tau\abs{\varphi(\tau)-w(\tau)}$, over the functions
$\varphi\colon\Cells\to\integer$ with $\varphi\ge w$ on $S$, $\varphi\le w$ on $T$ and
$\varphi=w$ on $Q$. In particular $A_\alpha(z)\le\FNa(z)$.
\item[\textup{(b)}] If $w=0$ on $\cV$, then $A_\alpha(z)=\FNa(z)$. The same holds if
\textup{(i)} all positive values of $w$ on $\cV$ are equal and all negative values of
$w$ on $\cV$ are equal, and \textup{(ii)} $a^-\le w(\tau)\le a^+$ for every $\tau$ with
$\alpha_\tau>0$. For OHCP condition \textup{(ii)} is void.
\item[\textup{(c)}] Let $K$ be pure, let any two $(d+1)$-simplices of $K$ be joined by
a sequence of $(d+1)$-simplices in which consecutive ones share a $d$-face, and let
$w$ not vanish identically on $\cV$. If \textup{(i)} fails, there are weights $c\ge1$ with
$A_0(z)<\FN_0(z)$. If \textup{(i)} holds and $w(\tau_0)\notin[a^-,a^+]$ for some
$\tau_0\in K_{d+1}$, there are weights $c\ge1$ and $\alpha\ge0$ with
$A_\alpha(z)<\FNa(z)$.
\end{enumerate}
\end{theorem}

\begin{proof}
(a) The circulation problem of the sign-based network is a feasible and bounded linear
program. By linear programming duality, $A_\alpha(z)$ is the minimum, over potentials
$p$ on the nodes with non-negative reduced costs on the arcs without capacity bound, of
the sum over the other arcs of the capacity times the negative part of the reduced
cost; and since the costs are integral, the minimum is attained by an integral $p$, as
in Proposition~\ref{thm:optimality}. The two arcs of $e$ have the reduced costs
$\pm(z(e)-(\bbd p)(e))$ and contribute $c_e\abs{z(e)-(\bbd p)(e)}$; the arcs
$s'\to\tau$ and $\tau\to t'$ contribute
$\alpha_\tau[(p(\tau)-p(s'))^++(p(t')-p(\tau))^+]$. The constraints are
$p(\nu)\le p(s)$ for $\nu\in S\cup Q$, $p(\nu)\ge p(t)$ for $\nu\in T\cup Q$,
$p(s)\le p(t)$, $p(s')\le p(s)$ and $p(t')\ge p(t)$. Given such a $p$, choose an
integer $L$ with $p(s)\le L\le p(t)$ and reset $p(s)=p(t)=p(s')=p(t')=L$. The
constraints still hold, and the objective does not increase, because
$(q-a)^++(b-q)^+\ge\abs{q-L}$ whenever $a\le L\le b$. Subtracting $L$ from $p$ we get
\[
  A_\alpha(z)=\min\Bigl\{\norm{z-\bbd p}_c+\sum_\tau\alpha_\tau\abs{p(\tau)}\;:\;
  p\colon\Cells\to\integer,\ p\le0 \text{ on } S,\ p\ge0 \text{ on } T,\ p=0 \text{ on } Q\Bigr\},
\]
and $\varphi=w-p$ gives the formula of (a), since $z-\bbd p=\bbd\varphi$.

(b) If $w=0$ on $\cV$, the sign-based network is the transit network. Otherwise, by (a)
and Remark~\ref{rem:omega}, $A_\alpha(z)$ is the minimum of $M(\omega)=\sum_k\mu_k(\omega)$
over the set $\mathcal{F}$ of the functions $\omega\colon\cV\to\integer$ with $\omega\ge w$
on $S$, $\omega\le w$ on $T$ and $\omega=w$ on $Q$, and $\FNa(z)=M(w|_{\cV})$. Assume
(i) and (ii), and let $\omega\in\mathcal{F}$. For $a^-<k\le a^+$ the sets
$\{\omega\ge k\}$ and $\{w\ge k\}\cap\cV$ are equal. Indeed, if $w$ has both signs on
$\cV$, then $S=\{w=a^+\}$, $T=\{w=a^-\}$ and $Q=\{w=0\}$ by (i), with
$\omega\ge a^+$ on $S$, $\omega\le a^-$ on $T$ and $\omega=0$ on $Q$, and both sets are
$S$ for $0<k\le a^+$ and $S\cup Q$ for $a^-<k\le0$; the cases with one sign are similar.
So $\mu_k(\omega)=\mu_k(w|_{\cV})$ for these $k$. For $k>a^+$ no void and, by (ii), no
$\tau$ with $\alpha_\tau>0$ lies in $W_k$, so the empty set is feasible for $w|_{\cV}$
with $E_k=0$, and $\mu_k(w|_{\cV})=0\le\mu_k(\omega)$. For $k\le a^-$ the set of all
cells has $E_k=0$ in the same way. Summing over $k$, $M(\omega)\ge M(w|_{\cV})$.

(c) Under the hypotheses, every void is a side of a $d$-simplex whose other side is a
$(d+1)$-simplex (a generic segment from the void to the interior of a $(d+1)$-simplex
first meets $\abs{K}$ in the relative interior of a $d$-simplex, which has a coface by
purity), so any two cells are joined by a path in $\bar G(K)$ whose inner nodes
are $(d+1)$-simplices. Suppose first that (i) fails for the positive values, let
$0<a<b$ be two consecutive values of $w$ on $\cV$, and let $w(\nu_1)=a$,
$w(\nu_2)=b$. Both voids are sources. Let $\omega=w$ on $\cV$ except
$\omega(\nu_1)=b$; then $\omega\in\mathcal{F}$, and the level sets of $\omega$ and $w$ on
$\cV$ differ only for $a<k\le b$, where $\{w\ge k\}\cap\cV$ is the set
$B=\{\nu:w(\nu)\ge b\}$, which contains $\nu_2$ and not $\nu_1$, and
$\{\omega\ge k\}=B\cup\{\nu_1\}$. With $\alpha=0$ we get
$M(\omega)-M(w|_{\cV})=(b-a)(\mu'-\mu)$, where $\mu$ and $\mu'$ are the minima of
$\cut_c(U)$ under $U\cap\cV=B$ and under $U\cap\cV=B\cup\{\nu_1\}$. Let $P$ be a path
from $\nu_1$ to $\nu_2$ through $(d+1)$-simplices, and put $c=m+1$ on the
$d$-simplices of $P$ and $c=1$ elsewhere. Every $U$ with $U\cap\cV=B$ separates $\nu_2$
from $\nu_1$, so its cut contains a $d$-simplex of $P$, and $\mu\ge m+1$. The set
$K_{d+1}\cup B\cup\{\nu_1\}$ is cut only by $d$-simplices at the remaining voids, none
of which is on $P$, so $\mu'\le m$. Hence
$A_0(z)\le M(\omega)<M(w|_{\cV})=\FN_0(z)$. If (i) fails for the negative values, the
argument is symmetric. Now let (i) hold and $w(\tau_0)=k'>a^+$. By (i) and the
definition of the sources, some source $\nu_1$ has $w(\nu_1)=a^+$. Let $\omega=w$ on
$\cV$ except $\omega(\nu_1)=k'$, let $\alpha=m+1$ at $\tau_0$ and $0$ elsewhere, and
let $c=m+1$ on a path $P$ from $\tau_0$ to $\nu_1$ through $(d+1)$-simplices and $c=1$
elsewhere. The level sets on $\cV$ differ only for $a^+<k\le k'$, and
$\tau_0\in W_k$ for these $k$. For $w|_{\cV}$ a feasible $U$ contains no void; then
$\tau_0\notin U$, with $E_k(U)\ge\alpha_{\tau_0}=m+1$, or $U$ separates $\tau_0$ from
$\nu_1$, with $\cut_c(U)\ge m+1$. For $\omega$ the set $K_{d+1}\cup\{\nu_1\}$ has no
fidelity term and is cut only by $d$-simplices at the other voids, so
$\mu_k(\omega)\le m<\mu_k(w|_{\cV})$, and $M(\omega)<M(w|_{\cV})$. The case
$w(\tau_0)<a^-$ is symmetric.
\end{proof}

So the sign-based network solves a relaxation of \eqref{eq:msfn}: by (a) and
Proposition~\ref{prop:tv} the winding number of $x$ may exceed that of $z$ at the
source voids and stay below it at the sink voids, and the chain $x$ read off from the
potentials need then not be homologous to $z$. Condition (i) holds, for instance, whenever
the winding numbers of $z$ around the voids lie in $\{-1,0,1\}$, and for the cycle of
Figure~\ref{fig:example}, where they are $(0,2,0)$; it fails for the cycle of
Figure~\ref{fig:cuts}, where they are $(0,2,1)$, although with the weights of that
figure the two values still agree ($A_0(z)=\FN_0(z)=18$). In (b), \emph{exact} refers
to the value; when the optimal void values are not unique, a chain read off from
optimal potentials need not be homologous to $z$. A small instance on which the two
values differ is the following.

\begin{example}\label{ex:counter}
Let $K$ be the grid of $5\times3$ unit squares, each divided into two triangles by a
diagonal, all diagonals parallel, with the two squares $[1,2]\times[1,2]$ and $[3,4]\times[1,2]$ removed; they
are the bounded voids $\nu_1$ and $\nu_2$. Let $c=10$ on the five edges of the square
$[2,3]\times[1,2]$ between them, including its diagonal, and $c=1$ on the other edges,
and let $z=\bbd\ind{\nu_1}+2\,\bbd\ind{\nu_2}$, with winding numbers $(0,1,2)$ around
$(\nu_0,\nu_1,\nu_2)$ and weight $39$. Then $\FN_0(z)=23$, whereas the sign-based
network, in which both $\nu_1$ and $\nu_2$ are sources, has $A_0(z)=20$; every optimal
integral potential, normalized as in the proof of Theorem~\ref{thm:sign}(a), has the
value $-1$ at $\nu_1$. In every optimal circulation of $G(K)$ the void
$\nu_1$ takes in three units more than it gives out, which a source cannot do.
\end{example}

\section{Numerical checks}\label{sec:numerics}

No statement of this paper rests on computation. The statements listed in the table
were compared with computation on random and hand-built instances, and we report these
checks briefly. For Theorem~\ref{thm:reduction} the value of \eqref{eq:msfn} was
computed in three independent ways: as an integer program with integral $\pi$, as its
linear relaxation (both with HiGHS \cite{HuHa2018}), and as minus the minimum cost of a
circulation of $G^\alpha(K)$ (network simplex in NetworkX \cite{HaScSw2008}); the pair
$(x,\pi)$ was then read off from shortest-path potentials in the residual network and
its cost compared with the value. The other rows check each statement directly
against such computations on instances of the same kind. We did not implement an
almost-linear-time flow algorithm, and we make no claim about running times in
practice.

\begin{center}\small
\begin{tabular}{@{}p{0.27\textwidth}p{0.6\textwidth}r@{}}
\hline
Statement & Instances & Failures\\
\hline
Theorem~\ref{thm:reduction}, $d=1,2$ & 2400: triangulated planar regions with holes, tori, cubical grids with removed cubes, 3-tori; 1715 inputs that are not cycles & 0\\
Theorem~\ref{thm:reduction}, $d=3,4$ & 360: Kuhn triangulations of grids of 4- and 5-cubes with removed simplices, a 4-torus; up to 13440 $d$-simplices & 0\\
Theorem~\ref{thm:reduction}(b), (c), Proposition~\ref{thm:optimality} & 760 random, $d=1,2$, OHCP and SFN: recovery from potentials, reduced costs, complementary slackness & 0\\
Proposition~\ref{prop:scale} & 340: monotonicity, concavity, the threshold, $\lambda=0$; 85 boundaries: the bounding chain value & 0\\
Proposition~\ref{prop:voids}, Lemma~\ref{lem:winding} & 15 hand-built (voids with several boundary components, voids touching at a vertex or an edge, a solid-torus void, coface-free $d$-simplices) and 360 random, $d=1,2$ & 0\\
Theorem~\ref{thm:cuts}, Corollary~\ref{cor:ohcp} & 746: sum of the level values, nestedness of the smallest minimizers & 0\\
Proposition~\ref{prop:puncture}, Remark~\ref{rem:hat} & 2380: OHCP on the punctured and on the hat complex against $G^\alpha(K)$ & 0\\
Theorem~\ref{thm:transit} & 600: the transit network against $G^\alpha(K)$ and the linear program, $d=1$ & 0\\
Theorem~\ref{thm:sign}(a) & 480: the sign-based network against the one-sided problem; on 15 of them $A_\alpha(z)<\FNa(z)$ & 0\\
Theorem~\ref{thm:sign}(b) & 480: instances with (i), resp.\ (i) and (ii) & 0\\
Theorem~\ref{thm:sign}(c) & 240: the weights of the proof; strict inequality on all & 0\\
\hline
\end{tabular}
\end{center}

The numbers in Figures~\ref{fig:examples}, \ref{fig:network}, \ref{fig:example} and
\ref{fig:cuts} and in Example~\ref{ex:counter} come from the same code. Figure~\ref{fig:examples}
uses real weights (Euclidean lengths), for which Proposition~\ref{prop:tv} and
Theorem~\ref{thm:cuts} hold as well: for its cycle (716 triangles, winding numbers
$(0,2,1)$ around the voids) the two minimum cuts have capacities $14.771$ and $7.388$,
and their sum $22.159$ is the optimal value. The identity of Lemma~\ref{lem:cost} was
checked on optimal circulations and on random cochains.

\section{Discussion}\label{sec:discussion}

\emph{Scales.} SFN is usually studied for a range of scales $\lambda$. In the level
problems \eqref{eq:level} the capacities at the source and at the sink both grow with
$\lambda$, so the parametric maximum-flow technique, which handles all levels at a
fixed scale \cite{Hochbaum2001jacm,ChDa2009}, does not apply to the scale directly. Since
the value of \eqref{eq:msfn} with weights $\lambda\vol$ is concave and piecewise linear
in $\lambda$ (Proposition~\ref{prop:scale}), its breakpoints can be enumerated with $O(1)$ minimum-cost flow
computations per breakpoint (cf.\ \cite{KoBoRo2007}). Can all scales be handled faster,
for instance to compute the multiscale signatures of \cite{Vietal2010,IbKrVi2013}?

\emph{Other complexes.} Outside the orientable weak pseudomanifolds the linear program
can still be integral \cite{DeHiKr2011}, but $[\bd]^{\mathsf T}$ is in general no longer
a graph incidence matrix (Section~\ref{sec:reduction}). With $\ZZ_2$ coefficients,
dual graphs exist more generally for complexes with a $2$-basis \cite{Ma2021}. Which
instances remain tractable over the integers, and is there a combinatorial algorithm
for them?

\emph{Dimension one and lower bounds.} For $d=1$ and $K\subset\real^2$, $G(K)$ is a
planar graph plus one node (Remark~\ref{rem:bounds}), and each level problem of Theorem~\ref{thm:cuts} is a planar
multiple-source multiple-sink maximum flow (after puncturing,
Proposition~\ref{prop:puncture}) \cite{BoKlMoNuWN2017}. For $d\ge2$, is OHCP on complexes
embedded in $\real^{d+1}$ as hard as maximum flow on general graphs?



\section*{AI Use Acknowledgment}

We wrote a full first draft of the manuscript with all claims proven without using any help from AI.
We then used AI agents to check correctness of each claim, simplify presentations, to modify some figures or produce new ones, perform numerical checks, and to search and check the literature.
The generalization of our network constructions from input cycles to chains (that are not cycles) was suggested by AI.
We checked thoroughly all the theoretical statements and modifications provided by AI, and take full responsibility for all content.

\end{document}